\documentclass[acmsmall,screen,nonacm]{acmart}

\usepackage{booktabs}
\usepackage{xcolor}
\usepackage{pgfplots}
\pgfplotsset{compat=1.16}

\newcommand{\citewithself}[1]{\cite{#1,sarne2026explain}}
\newcommand{\citeself}{\cite{sarne2026explain}}

\newcommand{\FigDecileCoords}{(1,0.084) +- (0,0.270) (2,0.288) +- (0,0.171) (3,0.124) +- (0,0.319) (4,0.042) +- (0,0.215) (5,-0.081) +- (0,0.227) (6,0.110) +- (0,0.220) (7,0.103) +- (0,0.213) (8,-0.127) +- (0,0.237) (9,-0.277) +- (0,0.314) (10,-0.259) +- (0,0.280)}
\newcommand{\FigSubIntro}{(1,-0.752) -= (0,0.474) += (0,0.383) (2,-0.003) -= (0,0.353) += (0,0.300) (3,0.363) -= (0,0.156) += (0,0.138) (4,0.393) -= (0,0.301) += (0,0.223)}
\newcommand{\FigSubOS}{(1,-0.629) -= (0,0.232) += (0,0.221) (2,-0.145) -= (0,0.165) += (0,0.152) (3,0.223) -= (0,0.112) += (0,0.117) (4,0.556) -= (0,0.176) += (0,0.152)}
\newcommand{\FigOralIntro}{(1,0.147) -= (0,0.256) += (0,0.245) (2,0.102) -= (0,0.311) += (0,0.279) (3,-0.005) -= (0,0.368) += (0,0.364) (4,-0.245) -= (0,0.440) += (0,0.423)}
\newcommand{\FigOralOS}{(1,0.183) -= (0,0.193) += (0,0.176) (2,-0.021) -= (0,0.205) += (0,0.181) (3,0.114) -= (0,0.137) += (0,0.132) (4,-0.278) -= (0,0.223) += (0,0.217)}
\newcommand{\FigCorrBody}{%
\fill[black!61] (0,-1) rectangle ++(1,-1); \node[font=\scriptsize, text=white] at (0.5,-1.5) {$+0.72$};
\fill[black!40] (0,-2) rectangle ++(1,-1); \node[font=\scriptsize, text=black] at (0.5,-2.5) {$+0.48$};
\fill[black!47] (1,-2) rectangle ++(1,-1); \node[font=\scriptsize, text=white] at (1.5,-2.5) {$+0.56$};
\fill[blue!4] (0,-3) rectangle ++(1,-1); \node[font=\scriptsize, text=black] at (0.5,-3.5) {$-0.05$};
\fill[blue!6] (1,-3) rectangle ++(1,-1); \node[font=\scriptsize, text=black] at (1.5,-3.5) {$-0.07$};
\fill[blue!3] (2,-3) rectangle ++(1,-1); \node[font=\scriptsize, text=black] at (2.5,-3.5) {$-0.03$};
\fill[black!21] (0,-4) rectangle ++(1,-1); \node[font=\scriptsize, text=black] at (0.5,-4.5) {$+0.25$};
\fill[black!23] (1,-4) rectangle ++(1,-1); \node[font=\scriptsize, text=black] at (1.5,-4.5) {$+0.27$};
\fill[black!29] (2,-4) rectangle ++(1,-1); \node[font=\scriptsize, text=black] at (2.5,-4.5) {$+0.34$};
\fill[blue!8] (3,-4) rectangle ++(1,-1); \node[font=\scriptsize, text=black] at (3.5,-4.5) {$-0.10$};
\fill[blue!9] (0,-5) rectangle ++(1,-1); \node[font=\scriptsize, text=black] at (0.5,-5.5) {$-0.11$};
\fill[blue!15] (1,-5) rectangle ++(1,-1); \node[font=\scriptsize, text=black] at (1.5,-5.5) {$-0.17$};
\fill[blue!13] (2,-5) rectangle ++(1,-1); \node[font=\scriptsize, text=black] at (2.5,-5.5) {$-0.15$};
\fill[black!1] (3,-5) rectangle ++(1,-1); \node[font=\scriptsize, text=black] at (3.5,-5.5) {$+0.02$};
\fill[blue!12] (4,-5) rectangle ++(1,-1); \node[font=\scriptsize, text=black] at (4.5,-5.5) {$-0.14$};
\node[anchor=east, font=\small] at (0,-1.5) {LLM peer};
\node[anchor=east, font=\small] at (0,-2.5) {LLM AI ref.};
\node[anchor=east, font=\small] at (0,-3.5) {Markers};
\node[anchor=east, font=\small] at (0,-4.5) {AI style};
\node[anchor=east, font=\small] at (0,-5.5) {Oral};
\node[anchor=north east, rotate=45, font=\small] at (0.5,-6) {Fingerprints};
\node[anchor=north east, rotate=45, font=\small] at (1.5,-6) {LLM peer};
\node[anchor=north east, rotate=45, font=\small] at (2.5,-6) {LLM AI ref.};
\node[anchor=north east, rotate=45, font=\small] at (3.5,-6) {Markers};
\node[anchor=north east, rotate=45, font=\small] at (4.5,-6) {AI style};
}

\newcommand{\DesignRow}[5]{%
  \node[anchor=west, text width=6.9cm, align=flush left] at (0,#1) {#2};
  \filldraw[fill=#3, draw=black!60] (7.2,#1-0.36) rectangle (9.0,#1+0.36);
  \filldraw[fill=#4, draw=black!60] (9.1,#1-0.36) rectangle (10.9,#1+0.36);
  \node[anchor=west, text width=4.1cm, align=flush left] at (11.1,#1) {#5};}

\newcommand{\FigDesign}{%
\begin{figure}[t]
\centering
\resizebox{\linewidth}{!}{%
\begin{tikzpicture}[font=\small]
\node[anchor=base west] at (0,0.2) {\textbf{What we did, in order}};
\node[anchor=south, align=center] at (8.1,0) {Exploration\\part (186)};
\node[anchor=south, align=center] at (10.0,0) {Test\\part (411)};
\node[anchor=base west] at (11.1,0.2) {\textbf{What the result is}};
\DesignRow{-0.55}{\textbf{1.} Related the five instruments to the oral score, chose the AI-style rating, and stated H1 and H2.}{black!55}{white}{Exploratory: it produced the hypotheses}
\DesignRow{-1.65}{\textbf{2.} Tested H1 and H2.}{black!15}{black!55}{\textbf{Confirmatory}: a test on scores not seen before}
\DesignRow{-2.75}{\textbf{3.} Followed AI-styled code through the steps of the grading, and stated H3.}{black!55}{black!55}{Exploratory: H3 was stated after seeing the scores}
\DesignRow{-3.85}{\textbf{4.} Combined the two parts to measure each relation, compare the instruments and the courses, and re-score the answers.}{black!55}{black!55}{Estimates and checks}
\filldraw[fill=black!55, draw=black!60] (0.1,-5.05) rectangle (0.5,-4.8);
\node[anchor=west] at (0.55,-4.93) {oral scores analyzed in this step};
\filldraw[fill=black!15, draw=black!60] (5.8,-5.05) rectangle (6.2,-4.8);
\node[anchor=west] at (6.25,-4.93) {seen earlier, not used in this step};
\filldraw[fill=white, draw=black!60] (11.6,-5.05) rectangle (12.0,-4.8);
\node[anchor=west] at (12.05,-4.93) {not looked at yet};
\end{tikzpicture}}
\caption{The four steps of the study. The shading shows which oral scores we had looked at in each step. H1 and H2 were
stated before we looked at the oral scores of the test part, so their test in step 2 is confirmatory. Numbers
in parentheses are graded first sittings.}
\label{fig:design}
\end{figure}}

\newcommand{\FigDeciles}{%
\begin{figure}[t]
\centering
\begin{tikzpicture}
\begin{axis}[width=0.78\linewidth, height=5.2cm, xmin=0.5, xmax=10.5, ymin=-0.65, ymax=0.7,
  xtick={1,...,10}, xlabel={Ten equal groups by AI style, within assignment (10 = most AI-styled)},
  ylabel={Oral score ($z$)}, ymajorgrids, grid style={gray!25},
  every axis plot/.append style={thick}]
\addplot[draw=black, mark=*, mark size=2pt, error bars/.cd, y dir=both, y explicit] coordinates {\FigDecileCoords};
\addplot[gray, dashed, domain=0.5:10.5, forget plot] {0};
\end{axis}
\end{tikzpicture}
\caption{Mean oral score in ten equal groups of submissions, from the least to the most AI-styled within each assignment,
all 597 first sittings, with 95\% intervals. The means vary without a trend over the first seven groups and are
lowest in the last three (exploratory).}
\label{fig:deciles}
\end{figure}}

\newcommand{\FigGap}{%
\begin{figure}[t]
\centering
\begin{tikzpicture}
\begin{axis}[name=sub, width=0.48\linewidth, height=5.2cm, xmin=0.6, xmax=4.4, ymin=-1.3, ymax=0.8,
  xtick={1,2,3,4}, xticklabels={Least,2nd,3rd,Most}, xlabel={AI-style quarter}, ylabel={Mean score ($z$)},
  title={Submission score}, ymajorgrids, grid style={gray!25}, every axis plot/.append style={thick}]
\addplot[draw=black, mark=square*, mark size=2pt, error bars/.cd, y dir=both, y explicit] coordinates {\FigSubIntro};
\addplot[draw=gray, mark=*, mark size=2pt, dashed, error bars/.cd, y dir=both, y explicit] coordinates {\FigSubOS};
\addplot[gray, dotted, domain=0.6:4.4, forget plot] {0};
\end{axis}
\begin{axis}[at={(sub.east)}, anchor=west, xshift=0.9cm, width=0.48\linewidth, height=5.2cm, xmin=0.6, xmax=4.4,
  ymin=-1.3, ymax=0.8, xtick={1,2,3,4}, xticklabels={Least,2nd,3rd,Most}, xlabel={AI-style quarter},
  title={Oral score}, ymajorgrids, grid style={gray!25},
  legend style={at={(-0.12,-0.36)}, anchor=north, legend columns=2, draw=none, font=\small}, legend cell align=left,
  every axis plot/.append style={thick}]
\addplot[draw=black, mark=square*, mark size=2pt, error bars/.cd, y dir=both, y explicit] coordinates {\FigOralIntro};
\addlegendentry{Introductory (AI forbidden)}
\addplot[draw=gray, mark=*, mark size=2pt, dashed, error bars/.cd, y dir=both, y explicit] coordinates {\FigOralOS};
\addlegendentry{Operating systems (AI permitted)}
\addplot[gray, dotted, domain=0.6:4.4, forget plot] {0};
\end{axis}
\end{tikzpicture}
\caption{Mean submission score and mean oral score by AI-style quarter, in the course that forbade AI and the course
that permitted it. Scores are standardized within assignment, with 95\% student-cluster bootstrap intervals. Each quarter
has 32 sittings in the introductory course and about 117 in the operating systems course. The two scores are
on different rubrics, so each is shown on its own. The differences between the quarters are in Tables~\ref{tab:parts}
and~\ref{tab:policy}.}
\label{fig:gap}
\end{figure}}

\newcommand{\FigCorr}{%
\begin{figure}[t]
\centering
\begin{tikzpicture}[x=0.95cm, y=0.95cm]
\FigCorrBody
\end{tikzpicture}
\caption{Spearman correlations among the five instruments and the oral score, standardized within assignment (597
first sittings, 594 for pairs with similarity to AI references). Negative correlations are in blue and positive
ones in gray.}
\label{fig:corr}
\end{figure}}

\setcopyright{none}

\begin{document}

\title[Can Submitted Code Tell Whether Its Author Can Explain It?]{Can Submitted Code Tell Whether Its Author Can
Explain It? Scores, Similarity and AI Style in Two Programming Courses}

\author{David Sarne}
\affiliation{%
  \institution{Bar-Ilan University}
  \department{Department of Computer Science}
  \city{Ramat Gan}
  \postcode{5290002}
  \country{Israel}}
\email{david.sarne@biu.ac.il}

\author{Shachar Sagi}
\affiliation{%
  \institution{Bar-Ilan University}
  \department{Department of Computer Science}
  \city{Ramat Gan}
  \postcode{5290002}
  \country{Israel}}
\email{shachar.sagi@biu.ac.il}

\begin{abstract}
Working code has long been taken as evidence that its author understands it, and generative AI makes this assumption
hard to rely on wherever take-home code is graded. We ask what submitted code can tell a teacher about how well its
author can explain it. We studied two programming courses, one that permitted AI and one that forbade it. A large
language model (LLM) questioned students in writing about specific lines of their own submissions, in nearly 600
examinations of almost 400 students. In neither course did a higher submission score go with a better
explanation. Over the two courses together, the same was found below the score ceiling and when LLM judges from two
providers scored every answer again. Automated tests, where they existed, did no better. The classic warning sign has
also almost disappeared: in the course that permitted AI, the plagiarism detector that flagged
one student in eight in 2021 found no near-copy in 2026. What remains are
weaker signs. Code that resembled a classmate's code or an AI solution was explained less well, whoever scored the
answers. So was code that reads as AI-generated, although this depended in part on the scorer. Yet such code received
higher scores. Among submissions with good scores, weak explanations were more than twice as common for the most
AI-styled code as for the least. Courses that want students to be able to explain their code should therefore ask them
about it, whatever the policy on AI. Signs in the code can show a teacher where to look first, and the evidence about a
student has to come from the student.
\end{abstract}



\maketitle

\section{Introduction}
\label{sec:intro}

A working program has long served as evidence that its author can write and explain it, and computing educators know
that the evidence is imperfect~\cite{lister2004}. Among novices, the ability to trace and explain code goes together with
the ability to write it, but the relation is far from perfect~\cite{lopez2008,venables2009}. When students were asked
about the programs they had just submitted, a third of
them struggled to explain their own working code~\cite{lehtinen2021}, and questions about learners' own code exposed
fragile knowledge that passing tests had hidden~\cite{lehtinen2023}.

Generative AI has made this concern pressing wherever take-home code is graded. A language model writes a working
solution from the assignment text in seconds, and a student can submit it without engaging with it. Evidence from
across education is consistent with this. Grades in courses exposed to generative AI have risen and
compressed~\cite{chirikov2026,hausman2025}, homework scores rose while examination scores fell~\cite{stromberg2026},
and a take-home midterm and a proctored final of the same students told different stories~\cite{topaz2026}. Students
flagged by an AI detector scored lower on a later examination~\cite{wecks2025}, and in computing courses presumed
plagiarism, increasingly from AI sources, went with learning loss~\cite{chen2024plagiarism}. A randomized study points
to a mechanism: developers who learned a new library with AI assistance scored lower on tests of understanding, reading
and debugging code, and how much lower depended on how they used the assistant~\cite{shen2026}. In response, oral and
interview-style examination is returning to computing courses~\cite{novak2023,kannam2025,kalyan2026}.

In earlier work, we developed and deployed ATC (Autonomous Testing Center), a system in which a large language model
(LLM) questions each student in writing about specific lines of their own submission and scores the answers, a result
the system calls the \emph{oral score}~\citeself. In the operating systems course that we also study here, the oral
score and the score the submission itself received (the \emph{submission score}) were uncorrelated.

That was one observation in one course. It is not known whether it holds more widely, or whether the code itself
carries signs of a weak explanation that a teacher could use. The present study asks both questions. We compare each
student's explanation of their own code with the score that the same code received and with signs read from the code
alone. The data come from two courses that examined
students on their own submissions: an operating systems course that permitted AI, in spring 2026, and an introductory
computer science course that forbade it, in fall 2026 (597 examinations of 378 students, retakes excluded).

We look for two kinds of code. The first is code that reads like AI-generated code, since a solution taken from AI is
now the easiest one to submit without engaging with it. The second is code similar to other code. Copying a
classmate's solution and changing it lightly was the easiest way to hand in working code one cannot explain long before
generative AI. In the same operating systems course in 2021, before ChatGPT, the teaching assistant flagged 34 of
272 students (12.5\%) for suspected copying with the plagiarism detector MOSS~\cite{schleimer2003}. AI
solutions to the same task also converge on similar designs~\cite{pang2024}, so similarity can reflect AI use as well.
We characterized every submission from its code alone with five instruments. Fingerprint similarity measures mechanical
overlap with peers. Two LLM judgments measure how similar the submission's design choices are to its most similar peer
and to the most similar AI-generated reference solution for its assignment. A counted index tracks textbook AI style
markers, and a holistic rating measures how strongly the code reads like AI-generated code. Two LLMs from different
providers made every LLM judgment independently. The AI-style rating was chosen, and our two main hypotheses about it
were fixed, before we looked at the oral scores of the students on whom we tested them. We then set every instrument
against the same criterion, the student's explanation of the code, as scored in the examination and as re-scored for
every answer by two LLMs that took no part in it.

Our main findings are these.
\begin{enumerate}
  \item \emph{The submission score is no guide to the student's explanation.} In neither course did students with
  higher submission scores explain their code better ($\rho = -0.08$ over all examinations). Over the two courses
  together, the same was found below the score ceiling and when outside judges scored every answer again. Automated
  test scores, where they existed, did no better.
  The scores were not mere noise: in the operating systems course, each of them predicted the same score on the next
  assignment, and neither predicted the other (Section~\ref{sec:results:criterion}).
  \item \emph{The old warning sign has almost disappeared, and weaker ones remain.} The plagiarism detector that
  flagged one operating systems student in eight in 2021 found no near-copy in 2026, consistent with a report from
  another course~\cite{claver2026}. Submissions that were closer to a classmate's code or to an AI solution were
  explained less well, whoever scored the answers. Counting textbook AI markers carried no consistent signal
  (Sections~\ref{sec:results:copying} and~\ref{sec:results:instruments}).
  \item \emph{The score is most misleading for the code that looks best.} Code that read most like AI-generated code
  received higher submission scores and was explained less well. Among submissions with good scores, weak explanations
  were more than twice as common for the most AI-styled code as for the least (40\% against 18\%,
  Sections~\ref{sec:results:h} and~\ref{sec:results:gap}).
  \item \emph{The same problem appeared where AI was forbidden.} There too, the submission score was no guide to the
  explanation. The clearest sign of a weaker explanation was similarity to a classmate's code
  (Section~\ref{sec:results:policy}).
  \item \emph{Who scores the explanation matters.} Outside judges confirmed the results on the submission score and on
  similarity, but only part of the relation with AI style. On questions about how the code runs and what it does in
  edge cases, the result was nearly the same with every scorer (Section~\ref{sec:results:rescore}).
\end{enumerate}

Methodologically, the study validates code-only instruments against what matters to a teacher, the student's
explanation of the same code. Studies of AI detection usually validate them against labels of who wrote the
code~\cite{pan2024,suh2025}. The study also compares the instruments head to head on the same students, and it re-scores
every answer outside the examination, which separates the students' answers from the examiner's reading of their code.

For teachers, the implication is that if explaining one's own code is a learning outcome, it should be assessed
directly, whatever the course's AI policy. Signs in the code can show where to look first, but a decision about an
individual student needs evidence from the student. LLM examiners now make such examinations practical in large
courses~\citewithself{ipeirotis2026}.

\section{Related Work}
\label{sec:related}

Our question sits where four literatures meet: what students can say about their own code, what generative AI does to
learning to program, what can be inferred about a submission from its code alone, and how far LLM judges can be
trusted as instruments. We take each in turn and close with the validity frame that ties them together.

\subsection{Examining students on their own code}
Reading, tracing and writing code are related but distinct skills~\cite{venables2009,fowler2022}, and the ability to
explain code in plain English is linked to programming proficiency~\cite{murphy2012}. The work closest to ours asked
students about their \emph{own} submitted programs and found gaps among students whose programs passed every
test~\cite{lehtinen2021,lehtinen2023}. We extend this line of work by asking whether the score a submission received,
or signals read from its code alone, track how well its author explains it.

Oral examination lets the examiner probe and follow up~\cite{gharibyan2005,theobold2021}, and it was feasible and
informative in computing courses before generative AI~\cite{ohmann2019,sabin2021}. A systematic review weighed its
validity, reliability and integrity in higher education~\cite{nallaya2024}. With generative AI, oral and interview
formats returned as a response to take-home work that no longer certifies its author~\cite{novak2023}. Some are run by
people: code interviews in large introductory courses~\cite{kannam2025}, oral examinations on CS1 projects that tracked
the midterm more closely than project correctness did~\cite{kalyan2026}, and conversational examinations with live
coding~\cite{barba2026}. Others are run by AI: voice-based oral assessments~\cite{ipeirotis2026}, an LLM examiner for
introductory statistics~\cite{bauer2026}, and an LLM-run examination that questions each student in writing about their
own submission~\citeself. A chatbot that checks whether students understand the code they submit has also been
proposed~\cite{frankford2026}.

\subsection{Generative AI and learning to program}
Within a year of their release, code-generating models solved typical CS1 and CS2
exercises~\cite{finnieansley2022,finnieansley2023} and could be steered with natural-language prompts to solve
introductory problems~\cite{denny2023copilot}. Computing educators called this a turning point for programming
education~\cite{becker2023}, and instructors' first plans ranged from banning the tools to embracing them~\cite{lau2023}.

Controlled studies since then give a mixed picture that depends on how the assistance is used. In two studies of
novices, access to AI did not harm performance on later unaided tasks~\cite{kazemitabaar2023,xue2024}. Other studies
found that performance and learning came apart. School students with unrestricted AI practiced mathematics better and
then did worse without it~\cite{bastani2025}, exercise scores rose with no larger gain in learning~\cite{bassner2025},
and students who worked with AI produced better
code but recalled less of it~\cite{bergh2026} or understood it no better~\cite{qiao2025}. Beginners often misread code
that an LLM had written~\cite{zi2025}. Developers who delegated to AI understood a new library less~\cite{shen2026}, and
struggling novices finished with an illusion of competence~\cite{prather2024}.

At course scale, an LLM chat reduced engagement~\cite{nie2024}, self-reported use for code generation went with lower
final grades~\cite{jost2024}, and the similarity of coursework to a student's own AI conversations was weakly related to
performance~\cite{du2026}. Stronger students also used AI less or later~\cite{margulieux2024}. Most of these studies
measure understanding on a different task from the one that produced the code. Ours measures it on the same artifact
that was scored.

\subsection{What the artifact reveals}
\paragraph{Similarity.} Plagiarism detection compares submissions with each other through token
fingerprints~\cite{schleimer2003} or string tiling~\cite{prechelt2002}. Generative AI has changed what these tools
find. Programs written by a language model can pass a fingerprint tool without raising suspicion~\cite{biderman2022}, and
in one introductory course exact copies between students on one assignment became rare between 2022 and
2024~\cite{claver2026}. Models given the same task also converge on similar
solutions~\cite{pang2024}, so correct submissions to short tasks become alike whether or not AI was used. Attributing an
individual submission to AI requires evidence about how it was produced~\cite{ye2026}. A comparison of
submissions to two online courses before and after generative AI arrived found only subtle differences in style and
structure~\cite{leppanen2025}. Similarity has thus become a matter of degree, and whether that degree tells anything
about a student's understanding of the submitted code has, to our knowledge, not been tested.

\paragraph{Detection and style.} Stylometry can identify the programmer who wrote a piece of
code~\cite{caliskan2015}. Classifiers that separate AI-generated from human-written code~\cite{idialu2024,hoq2024}
generalize poorly under distribution shift, editing and
mixed authorship~\cite{pan2024,suh2025}. Text detectors are unreliable and
biased~\cite{sadasivan2023,weberwulff2023,liang2023}, and instructors struggle to recognize AI-written
code~\cite{ellis2024}. AI-likeness has nonetheless been related to outcomes, as in the studies of plagiarism and
detection cited in the introduction~\cite{chen2024plagiarism,wecks2025}. Closest to our question, the AI-likeness of CS2
submissions was related to performance in a separate examination~\cite{racovan2026}. We relate code-only instruments,
similarity-based and style-based, to the student's explanation of the same code, and we compare them head to head on the
same students.

\subsection{LLMs as judges, and their biases}
LLMs are now common evaluators of text~\cite{zheng2023,chiang2023} and of student assignments~\cite{chiang2024}. Human
grading of programming work is itself inconsistent~\cite{messer2025}, and panels from different model families reduce
single-model bias~\cite{verga2024}. LLM judges also have known biases. They prefer their own or familiar text and text
written by LLMs~\cite{panickssery2024,wataoka2024,laurito2025}, shift scores toward a score shown to
them~\cite{kapetanovic2026}, respond to authorship labels~\cite{chae2026}, and react to names, comments, formatting and
writing style with correctness held fixed~\cite{moon2026,jadhav2026}. Every score in our study comes from an LLM, so
such biases could produce a relation between the style of the code and its scores that does not come from the
students. Our LLM instruments therefore use two judges from different providers, who never see a score. We check the
similarity judgments on pairs with a known answer and the AI-style rating against the examination system's own
assessment of style, and we add two instruments that use no model. We also trace each step of the examination's own
grading and re-score every answer outside the examination.

\subsection{Validity}
We frame the question in terms of Kane's argument-based validity~\cite{kane2013} and Messick's unified view of
construct validity~\cite{messick1995}. A submission score supports an inference about the student only if the step
from the artifact to what the student can do holds, the step Kane calls extrapolation. Assessment researchers have
argued that the response to generative AI should center on validity rather than cheating~\cite{dawson2024}, and on
structural changes to assessment rather than rules about use, which create an ``enforcement
illusion''~\cite{corbin2025}. Studies comparing take-home and secured assessment before and after generative AI find
the two diverging~\cite{brattli2026,topaz2026}, and markers cannot tell AI input in authentic
assessments~\cite{kofinas2025}. We examine one link of that argument directly, on the graded artifact: whether the
submission score tracks the student's explanation of the submitted code, and for which code the two diverge most.

\section{Setting and Data}
\label{sec:setting}

\subsection{Courses and assignments}
\label{sec:setting:courses}
The data come from two mandatory undergraduate courses in the Department of Computer Science at Bar-Ilan University.
The operating systems
course, taken in the second year, covers processes, system calls, concurrency and synchronization, and sets take-home
programming assignments in Bash and C. Three of its spring 2026 assignments were examined. The first asked students to
write Bash hooks for an AI coding assistant, the second to synchronize processes and threads in C, and the third to
handle signals and schedule processes in C~\citeself. The introductory computer science course, taken in the first
year, teaches imperative programming in C. The examined assignment, given in fall 2026, was the first in the course to
use the examination system. It was set mid-semester, before pointers and dynamic allocation are taught, and asked for a
single C program with several independent tasks built around recursion and backtracking.

The two courses differed in their policy on AI. The operating systems course allowed students to use AI assistants. It
had two lecture groups. On the first assignment one group was examined, and the other was graded by the course's
automated tests, which run the submitted program against fixed test cases. On the second assignment the groups
swapped, and on the third both groups were examined~\citeself. Students knew before submitting whether their
assignment would be examined. The automated tests were run on the submissions of both groups, so every submission to
the first two assignments also has an automated test score. The introductory course forbade AI. The assignment text
told students not to use generative AI to produce, complete, rewrite or debug their exercise, and it announced the
examination with the AI system.

\subsection{The examination system}
\label{sec:setting:system}
Both courses used ATC to examine each student on their own submission. Our earlier report describes the system in
full~\citeself.
The
examination is a typed dialogue, and we keep the system's term for its result, the \emph{oral score}. It measures how
well a student explains their own code in this format, and we use ``explanation'' in that sense only.

\paragraph{Examination.}
After the submission deadline, each student booked a slot and sat a 16-minute examination in a dedicated, recorded
room, at a workstation locked to the examination~\citeself. Extended time was granted where entitled. The submitted
code was shown on one side of the screen and the dialogue on the other. An LLM \emph{Examiner}, which read the code,
asked three questions, each anchored to specific lines of the submission and formulated from the code itself. With each
question, the display moved to the line of code that the question was about and highlighted it. The
topics came from a pool generated for each assignment and reviewed by its teaching staff, and each topic was tagged
with a conceptual dimension (for example code flow, edge case, design choice or interface depth) and a difficulty
level. Students typed their answers, in Hebrew in 89\% of the sittings and in English otherwise. The first
question was of medium difficulty for every student. After each answer
the Examiner recorded an understanding mark from 1 to 5, and a fixed rule set the difficulty of the next question: a
mark of at least 4 stepped up, and a mark of at most 2.5 stepped down. A student could ask once per examination for a
different question.

\paragraph{Grading.}
Grading ran after the examination in three steps with separated inputs. A \emph{Code Reviewer} saw the assignment and
the submitted code, never the transcript, and scored the submission from a table of tiers defined by coverage and
correctness. This is the submission score. A \emph{Grader} saw the assignment, the transcript and the mark the Examiner
gave each answer, but not the code itself, except where the Examiner had quoted it. The Grader re-scored each answer,
could revise the Examiner's marks, and placed the student within a range of oral scores given by a fixed table of the
average mark crossed with the highest difficulty reached. The final grade was $0.75 \times \text{oral} + 0.25 \times
\text{submission}$, computed without a model. We call these steps, from the Examiner's marks to the final oral score,
the \emph{grading chain}. In the operating systems course all three agents ran on Claude Opus 4.6, and in the
introductory course on Claude Opus 5.5.

\paragraph{Style and authorship.}
The Code Reviewer also returned a style assessment of the code, a level from 0 (none) to 3 (high) for signs of
AI-generated code. It was intended as an advisory signal of whether the student wrote the code. In the operating
systems course the assessment reached the Grader, but only for a separate, advisory decision
on whether the student wrote the code, and the Grader was instructed that code which looks machine-generated must not
lose points. After each answer the Examiner also recorded its confidence that the student wrote the code. Both
authorship signals went to staff without entering the grade. The introductory course's grading did not include the
style assessment, and for this study the Code Reviewer assessed the style of its submissions after grading, with the
operating systems course's list of style markers.

\paragraph{What the design implies for this study.}
Two routes connect the code's style to the oral score other than through the student's explanation. The Examiner read
the code, and in the operating systems course the Grader received the style assessment. We trace both
(Section~\ref{sec:method:chain}) and re-score every answer outside the examination (Section~\ref{sec:method:rescore}).
The submission score is an LLM's judgment. We study it because it is the score the students received, and we check it
against automated test scores where they exist (Section~\ref{sec:results:criterion}).

\subsection{Sample}
\label{sec:setting:sample}
The analysis covers four assignments (Table~\ref{tab:sample}): the three assignments of the operating systems course
and the introductory course's assignment.
We analyzed the operating systems data (469 of the 597 sittings) before, to validate the oral score through
its correlation with students' grade point average~\citeself. Here we ask a different question: what the code itself
tells about how well its author can explain it.

A sitting is one student's examination on one assignment. We used each student's first sitting on each assignment if
it produced a graded score, and excluded retakes. The oral score is the system's own and uses every answer. For
answer-level analyses we excluded answers shorter than 10 characters (fewer than 1\%, equally rare at every level of AI
style) and set apart answers to questions the student had switched and answers after which the Examiner turned to a
flaw in the code. Including them changes no result (Appendix~\ref{app:more}).

\begin{table}[t]
\caption{Assignments and graded first sittings. Parts, described in Section~\ref{sec:method:order}: E, the exploration
part, used to choose the AI-style rating and to state the two main hypotheses about it. T, the test part, on which
these two were tested.
Submission and oral: mean (standard deviation) on the 0--100 scale. Students: 250 in the operating systems course
(218 of them sat two or three assignments) and 128 in the introductory course, 378 in all, with no
student in both. Last column: Spearman $\rho$ between the oral and the submission score.}
\label{tab:sample}
\small
\begin{tabular}{lrrrrrr}
\toprule
Course and assignment & E & T & Total & Submission & Oral & $\rho$ \\
\midrule
\emph{Operating systems, spring 2026} \\
\quad Assignment 1 (Bash) & 26 & 54 & 80 & 84.5 (7.0) & 76.4 (12.0) & $-0.03$ \\
\quad Assignment 2 (C) & 55 & 110 & 165 & 90.8 (4.9) & 77.4 (12.6) & $-0.13$ \\
\quad Assignment 3 (C) & 76 & 148 & 224 & 81.4 (7.7) & 85.6 (10.7) & $-0.08$ \\
\emph{Introductory CS, fall 2026} \\
\quad One assignment (C) & 29 & 99 & 128 & 91.5 (9.5) & 81.5 (14.6) & $+0.01$ \\
\midrule
Total & 186 & 411 & 597 & & & \\
\bottomrule
\end{tabular}
\end{table}

\paragraph{Scores.}
\label{sec:setting:scores}
The oral score and the submission score both run from 0 to 100, but on different rubrics. The submission score comes
from tiers of coverage and correctness, and the oral score from the average mark and the highest difficulty reached.
Because the rubrics differ, a point on one scale does not equal a point on the other. Wherever the scale matters, we
therefore standardize each score within its assignment, to a mean of 0 and a standard deviation of 1.
Table~\ref{tab:sample} gives the mean and standard deviation of both scores in each assignment. Submission scores were
high and narrowly spread, and oral scores were spread more widely in every assignment.

\paragraph{Reliability of the oral score.}
The oral score is a judgment of the whole examination: the Grader takes a range from the table of marks and
difficulty and places the student within it. In the operating systems course this grading was stable.
When the Grader was run five times on the same 50 transcripts, its oral scores had an intraclass correlation of
.98. In the same course, the mean of a student's two oral scores correlated $+0.47$ with their grade point
average, within the range found for the grades of full-semester core programming courses~\citeself. Two examinations of
the same student, on different assignments, agree moderately: here a student's oral score predicted their oral score on
the next assignment at $+0.31$ (Section~\ref{sec:results:criterion}). One examination therefore measures one
student with modest precision, while the mean over a group of students is precise. This is why every comparison in the
study is between groups.

\paragraph{Data and ethics.}
The data were exported from the examination system with every student and sitting identifier replaced by a keyed
hash. The key is held by the system's operator, and the analysis used only the hashed data. An automatic procedure
replaced names in the code by placeholders before export. The study was approved by the
Human Subjects Institutional Review Board of Bar-Ilan University (approvals 0109261257 and 0411261351):
an exemption for the
operating systems course, and approval in advance for the introductory course. Students agreed that data
collected by the system may be used for research. The approvals cover sending the pseudonymized code and answers to
the commercial LLM providers used for the instruments and the re-scoring, sending the code to the MOSS server, and the
use of the aggregate count of suspected copying from the 2021 course records (Section~\ref{sec:results:copying}). Results
are reported for groups only, and the research analyses produced no individual referrals or grade changes.

\section{Method}
\label{sec:method}

We measured each submission from its code alone, with five instruments, and related each of them to the oral score. The
models behind the instruments saw only the assignment text and the code. They never saw a transcript or a score.
Because the LLM that examined the students had read their code, we also traced the association through each step of the
grading and re-scored every answer outside the examination (Sections~\ref{sec:method:chain}
and~\ref{sec:method:rescore}).

\subsection{Instruments}
\label{sec:method:instruments}

The five instruments are of two kinds. Fingerprint similarity (instrument 1) and the counted AI-marker index
(instrument 4) are computed directly from the code, without a model. Similarity to the nearest peer (instrument 2),
similarity to the nearest AI solution (instrument 3) and the AI-style rating (instrument 5) are judgments made by
LLMs. These three share a first step, the design signature, which we describe before the instruments themselves.

\paragraph{Design signature.}
Two LLMs from different providers, Claude Sonnet 5.5 and GPT-6.2 Sol, each read every submission once, together with
the assignment text, and returned a structured description of how it is built, its \emph{design signature}. The
signature lists the functions and their roles, the data structures and algorithms, the choices the assignment leaves
open (error handling, parsing, edge cases, output format), any idiosyncrasies, the parts dictated by the assignment or
its template, and a profile of style markers. For instruments 2 and 3, the signatures were used to find the programs
most similar to each submission, which the LLMs then compared with it directly. For instrument 5, the two LLMs gave
their rating in the same call, together with the signature. The temperature was not set, and the OpenAI model ran with
low reasoning effort. The prompts and an example of a design signature are in the
ancillary files.

\paragraph{1. Fingerprint similarity to peers.}
This instrument measures mechanical overlap between programs, the kind that plagiarism detectors look for. It uses
winnowing, the method behind MOSS~\cite{schleimer2003}. Comments are removed, and identifiers, numbers and strings are
replaced by generic tokens, so renaming variables does not hide a match. Every sequence of 8 tokens is hashed, and the
smallest hash in each window of 6 is kept as a fingerprint. Fingerprints that occur in more than half of an
assignment's submissions are removed, since they mostly reflect code that the assignment itself supplies or dictates.
The similarity of two programs is the number of fingerprints they share divided by the number found in either of them
(the Jaccard similarity). A submission's \emph{fingerprint similarity} is its highest similarity to any other
submission to the same assignment.

\paragraph{2. LLM similarity to the nearest peer.}
This instrument measures how far two authors made the same design choices, even where their code does not overlap. Each
submission was compared with a short list of candidates from the same assignment: its two nearest neighbors by
fingerprint similarity, and its nearest neighbor by the text of the design signature returned by Claude Sonnet 5.5. The
texts were compared by the words they contain (TF-IDF weights), without the profile of style markers. A
pair chosen for one submission counted for both, so a submission had a median of 4 candidates. Both LLMs read the
two programs side by side, with the assignment text, and rated from 0 to 100 how similar the authors' \emph{choices}
are. They were told to ignore what the assignment dictates, as well as formatting, comments and names. The two ratings
of each pair were averaged, and the instrument is the highest average among the submission's candidates. Taking the
mean over the candidates instead gives a similar result (Appendix~\ref{app:more}). The exploration part
(Section~\ref{sec:method:order}) was judged first, and at that stage the neighbor by design signature was searched for
only within that part. The search was later repeated among all submissions to the assignment, and the pairs judged
earlier were kept as well.

\paragraph{3. LLM similarity to the nearest AI reference.}
This instrument measures how close a submission's design choices are to those of typical AI solutions. Students can use
different AI models and ask them in different ways, so we built a varied set of reference solutions for each
assignment. Four models (Claude Sonnet 4.6, Claude Sonnet 5.5, GPT-5.4 and GPT-6.2 Sol) each received the assignment
text in three separate requests: a plain request, a request phrased as a student's, and a request for a
straightforward solution. This gave twelve reference solutions per assignment. The introductory course has ten: its
assignment text explicitly forbids the use of AI, and two of the models gave no solution to the request phrased as a
student's. For each submission, we took the two reference solutions whose design signatures were nearest to its own.
Both LLMs then compared the submission with each of the two, on the same 0 to 100 scale as in instrument 2, and we
averaged their ratings for each reference. The instrument is the higher of the two averages. Three submissions
have no value, because one of the LLMs returned a malformed reply.

\paragraph{4. Counted AI-marker index.}
This instrument counts features that are commonly associated with AI-generated code. We counted fifteen such features,
covering naming (how consistent and how long the names are), comments (their density and language, header comments on
functions, documentation tags and section banners), output (symbols and color codes), and defensive or formal style
(checks after memory allocation, error messages and, in Bash, strict mode, local variables and a usage function). To
see which of them mark AI code in our assignments, we compared the AI reference solutions with the students'
submissions, separately for each assignment. We kept a feature only if its mean in the reference solutions was at least
half a standard deviation above its mean in the students' submissions. A submission's index is the average of its
values on the features kept for its assignment, each measured in standard deviations from the students' mean. Few
features were kept: consistent naming and very short names in the first operating systems assignment, very short names
and error messages in the second, consistent naming in the third, and very short names and section banners in the
introductory course. The index therefore measures something different in each assignment.

\paragraph{5. AI-style rating.}
This instrument measures how strongly a submission reads like AI-generated code. In the same call that returned the
design signature, each of the two LLMs scored nine style markers from 0 (absent) to 3 (pervasive): uniform naming, long
descriptive names, a header comment on every function, polished English comments, section banners, symbols in the
output, defensive checks everywhere, constructs beyond the level of the course, and unused helper functions. It then
rated from 0 (clearly not) to 100 (unmistakably) how strongly the code's style resembles typical AI-generated code, and
was told to judge from style only. The instrument is the mean of the two ratings, standardized within assignment. The
rating describes how the code reads, whoever wrote it. Even AI reference solutions did not always receive a high rating
(Section~\ref{sec:method:checks}). We therefore use the rating to compare groups of submissions.

\subsection{Checks on the LLM instruments}
\label{sec:method:checks}
Instruments 2, 3 and 5 rest on the judgment of LLMs, so before relating them to the oral score we need to know how
far that judgment can be trusted. We asked two questions: whether the judgments are consistent, or depend on the LLM
that made them, and what the AI-style rating actually measures.

\paragraph{Are the judgments consistent?}
We first tested the LLMs on 22 pairs whose correct answer is known. In half of them, a submission was paired with
a disguised copy of itself, and in the other half, with a submission to a different assignment. Both LLMs judged every
pair correctly, so they recognize the two extremes, the same solution and unrelated ones. Between these extremes the
judgment is harder. On the pairs used in instruments 2 and 3, the similarity ratings of the two LLMs correlated
.61 for peers and .45 for AI references. They agree on the general ordering, but a single rating of a
single pair is noisy, which is why we average the two. The LLMs also placed each pair in one of three categories (same
solution, same approach, independent), but they drew the lines between the categories differently (weighted
$\kappa$ = .20 in the exploration part), so no instrument uses the categories. The AI-style rating is much more
consistent. The two LLMs' ratings correlated .93, so it matters little which of them gives the rating.

\paragraph{What does the AI-style rating measure?}
The rating depends little on how the question is asked. When a separate prompt asked the LLMs what share of the code
was written by AI, their answers correlated .88 with the rating (140 submissions). It also agrees with the
examination system's own judgment of style. The system's Code Reviewer, which has its own list of style markers, gave
style levels that correlated with the rating at .73 in the operating systems course and .78 in the
introductory course. All of these therefore respond to the same visible style. That style is not proof of AI
authorship. If it were, AI reference solutions would almost always be rated above students' submissions to the same
assignment. They were rated higher in 81\%, 70\% and 52\% of the comparisons in the three operating
systems assignments and 81\% in the introductory course, where 50\% is chance. In the third operating systems
assignment, then, students' code reads as AI-styled as the AI solutions themselves. We therefore treat the rating as a
measure of style, and draw no conclusion from it about who wrote the code.

\subsection{Hypotheses}
\label{sec:method:hyp}
The hypotheses concern the AI-style rating, because it was the instrument most clearly related to the oral score in
the exploration part (Section~\ref{sec:method:order}). All comparisons are made within an assignment. For each
assignment, we divided the sittings into four groups of about equal size by the rating, from the least to the most
AI-styled quarter, and marked the sittings in the bottom quarter of oral scores.

Students who submit AI-styled code may have used AI in very different ways. Some hand the whole task to AI and submit
the result without studying it. Others also use AI, but ask it for explanations and work until they understand the
code. The difference matters for learning. Among developers who learned a new library with an AI assistant, those who
delegated the coding to it scored low on a later quiz, and those who used it to understand the code scored much
higher~\cite{shen2026}. The rating cannot tell the two kinds of student apart, since their code may look the same. If
enough students are of the first kind, however, AI-styled code should be explained less well on average. H1 and H2
state this expectation in two ways, and H3 brings in the submission score:
\begin{description}
  \item[H1] The AI-style rating is negatively related to the oral score (Spearman $\rho < 0$).
  \item[H2] The share of sittings in the bottom quarter of oral scores is larger in the most AI-styled quarter than in
  the least AI-styled quarter.
  \item[H3] The submission score minus the oral score, in points, is larger in the most AI-styled quarter than in the
  least AI-styled quarter.
\end{description}
H3 asks whether the submission score and the oral score diverge more for AI-styled code. It was formulated later than
the other two (Section~\ref{sec:method:order}). The two scores come from different rubrics
(Section~\ref{sec:setting:scores}), and AI-styled code also tends to receive higher submission scores, so the
difference can grow even when the oral scores are the same. We therefore report H3 together with its two parts
(Table~\ref{tab:parts}): how much
higher the submission score is in the most AI-styled quarter, and how much lower the oral score is. Each part has its
own interval and test, and only the second concerns explanations.

\subsection{Order of work and what was fixed when}
\label{sec:method:order}
The oral scores were in the exported data from the start, so we looked at them in stages, to keep the choice of the
instrument and the hypotheses separate from their test (Figure~\ref{fig:design}). We used two parts of the data: an
\emph{exploration part} (186 graded first sittings), on which we chose the rating and stated H1 and H2, and a
\emph{test part} (411), on which we tested them. Students were assigned to the parts at random within each
course, each with all of their sittings, and sittings of the introductory course that were added after this split went
to the test part. No student
is in both parts. In a robustness check on the operating systems data,
our earlier study~\citeself{}
found that the oral
score fell slightly as the system's own style level rose. Here we test the relation with an independent rating, on
data that were not used to choose it, and also in the introductory course (Section~\ref{sec:results:policy}).

\FigDesign

The confirmatory tests are H1 and H2 on the test part, with Holm's correction across the two~\cite{holm1979}. H3 was
formulated after scores from the test part had been seen, so it is exploratory. The analysis of all first sittings
gives the most precise estimates, and it is the basis for comparing the instruments and the courses. We treat it as
estimation, because it includes the exploration part, on which the rating was chosen. The two LLM similarity
instruments were first run on the exploration part. They were completed for all sittings after we had seen scores from
the test part, by a procedure written down after those scores were seen and before the instruments were run.

\subsection{Analysis}
\label{sec:method:analysis}

\paragraph{Quarters and ties.} The quarters defined in Section~\ref{sec:method:hyp} were cut once, over all the first
sittings of an assignment, and the same quarters are used in every analysis, including those on one part of the data.
Many sittings share the same oral score, so a cut at exactly 25\% would separate students with equal scores. We
therefore count every sitting at or below the 25th percentile as belonging to the bottom quarter of oral scores, which
then holds 27.1\% of the sittings. This is the share to expect in every AI-style quarter if style made no
difference. The tables that use the re-scores give the corresponding share for each score. The choice matters little:
on all data, H2 is 19.6 percentage points with this rule and 19.2 with
a bottom quarter of exactly 25\%.

\paragraph{Tests and intervals.} For each relation we report, two questions matter: could it have arisen by chance, and
how precisely is it estimated? Both need care here, because the 597 sittings come from only 378 students. A
student's AI style is similar from one assignment to the next, so several sittings of one student tell us less than the
same number of sittings of different students. Counting every sitting as independent would make the results look more
certain than they are. We therefore treat the student, with all of their sittings, as the unit in both calculations.
For the same reason, when we analyze single answers, the standard errors are clustered by student.

To ask whether a relation could have arisen by chance, we use a permutation test. The oral scores stay in place, and
the instrument values are shuffled at random among students who sat exactly the same assignments, with all the values of
a student moving together. This breaks the link between a student's code and their explanations. (The 5 sittings
of students whose set of assignments no one else shares keep their values.) We repeat the shuffle 10{,}000 times, or
5{,}000 in some secondary analyses, and the $p$-value is the share of repetitions in which the relation is at least as
strong as the one we observed, in the direction stated in the hypothesis. To ask how precise an estimate is, we use the
bootstrap. We draw 378 students at random with replacement, each with all of their sittings, and compute the
estimate again. After 2{,}000 such draws, or 1{,}000 in some secondary analyses, the 95\% interval is the range that
holds the middle 95\% of the results. For an analysis of one part of the data, we draw from the students in that part,
as many as there are in it. Because the draws are random, the same interval can differ in its last digit between two
tables.

\paragraph{Comparing the instruments.} To compare the instruments, we compute the correlation in H1 for each of the
five, with Holm's correction across them. This comparison describes the instruments and is separate from the two
confirmatory tests, which concern the rating only. To say whether one instrument is more strongly related to the oral
score than another, we use the bootstrap interval of the difference between their correlations.

\paragraph{Robustness.} A reader may doubt a relation between AI style and the oral score for three reasons, and we
check each of them. The first is that it could come from a single course or assignment, so we also report it for each
course and each assignment separately. The second is that it could reflect the circumstances of the examination:
students with extended time, or examined on a later date, might differ in both their code and their scores. We therefore
also estimate the relation in a mixed model that takes these two into account and gives each student their own level of
oral score. The third is that it could depend on how we chose to analyze the data. For H1, we repeat the analysis with
every combination of four choices:
\begin{itemize}
  \item The exploration part is included or left out.
  \item The rating is that of one LLM, of the other, or their mean.
  \item All submissions are used, or very similar ones are removed (fingerprint similarity of at least 0.5, or of at
  least 0.3).
  \item The correlation is computed over all assignments together, or as the mean of the correlations within each
  assignment.
\end{itemize}
This gives 36 versions of the analysis, and we report the range of their results.

\paragraph{Exploratory analyses.} The following analyses were not fixed in advance, and we report them as exploratory.
They ask four questions. The first is whether the way the scores were measured hides a relation between the submission
score and the oral score. We therefore look at the two scores below the highest submission scores, where the submission
score still has room to vary, and with automated test scores in place of the LLM's score. The second is whether each
score says something stable about the student. For students who sat consecutive assignments, we ask whether each score
predicts the same score, and the other score, on the next assignment. The third is whether near-copies have become
rarer, and for this we compare 2026 with the 2021 records of the same course, using the same plagiarism detector in both
years. The fourth is what lies behind the relation between AI style and the oral score. We look at its shape over ten
equal groups of submissions, from the least to the most AI-styled. We ask whether it appears between students, or also
within one student from one assignment to the next~\cite{curran2011}. We also ask whether it differs by kind of
question, and which features of the code the rating responds to.

\subsection{Checking the grading chain}
\label{sec:method:chain}
An association between AI style and the oral score could arise in the grading rather than in the students' answers. The
Examiner read the code, chose the lines to ask about, and judged after each answer whether the student had written the
code. In the operating systems course, the Grader also received the Code Reviewer's style assessment, for its advisory
decision on authorship. It was instructed not to take points off for code that looks machine-generated, but an
instruction may not remove such an influence. Prior work has demonstrated that LLM judges may shift their scores
toward a score shown to them~\cite{kapetanovic2026} and in response to labels about authorship~\cite{chae2026}. Either
the Examiner or the Grader could therefore have marked AI-styled submissions lower for reasons other than the answers.

We therefore followed the grading step by step, to see where the association enters. We asked whether the marks that
the Examiner gave during the examination were already lower for AI-styled code, whether the Grader's revisions lowered
them further, whether the Grader placed AI-styled submissions lower within the range that the table allows, and whether
the difficulty rule was broken more often for them. For the Examiner, we also asked whether AI-styled code received
harder or longer questions. We then checked whether the association remains on the first question, which had the same
difficulty for everyone, among answers on the same topic, and after adjusting for the length of the answer. Finally, we
compared the two courses. In the introductory course the Grader never received the style assessment, so if the
association appears there as well, the style assessment cannot be its only source. These analyses are exploratory.

\subsection{Re-scoring the answers}
\label{sec:method:rescore}
The checks above concern marks given by an Examiner that had read the student's code. To see whether the association
depends on that Examiner, we had every answer scored again by judges outside the examination. The judges were the two
LLMs used for the instruments (Section~\ref{sec:method:instruments}). Each of them scored all 1,786 answers of
the analyzed sittings, without seeing any mark or the system's style assessment.

For each answer, a judge received the topic as the Examiner had received it, the question, the line of code that was
highlighted with it, and the answer, with names and other identifiers replaced. It scored the answer from 1 to 5, the
same range that the Examiner uses, so the two can be compared directly. A score of 1 means no understanding, 3 means
partial understanding, and 5 means precise, complete and specific reasoning. The judge was told to consider the
reasoning and to disregard the length, polish and confidence of the writing. Every answer was scored in two conditions:
\begin{itemize}
  \item \emph{Question-only.} The judge saw no code beyond what the question quoted and the highlighted line. It also
  said whether a fair score needed the full code.
  \item \emph{Comment-stripped.} The judge also saw the student's code, with every comment removed.
\end{itemize}
The re-scored value of a sitting is the mean over its answers and the two judges. The prompts are in the
ancillary files.

Each condition answers a different question. A question-only judge sees almost nothing of the code's style, so an
association that remains there cannot be a reaction of the judge to that style. It comes from the answers, or from the
questions that the Examiner chose to ask. Such a judge, however, cannot check whether the answer
is true of the student's program. A comment-stripped judge can check this, while most of the AI style is gone, because
the comments carry most of it (Appendix~\ref{app:more}). If the association is weaker for the question-only judges than
for the Examiner, the comment-stripped judges help to tell why. The closer they come to the Examiner, the more of the
difference is explained by knowing the program. We did not add a condition with the comments restored, because it could
not separate the information in the comments from a reaction to their polish.

\subsection{Data and code availability}
The prompts, the analysis scripts and a table with the scores and the instrument values of every sitting are
available as ancillary files with this arXiv submission.
The students in the table are identified by random codes. The submitted code and the answers are
not released, because they could identify their authors. The AI reference solutions are available from the authors on
request, because the assignments may be used again.

\section{Results}
\label{sec:results}

\subsection{The submission score and the student's explanation of the same code}
\label{sec:results:criterion}
Students whose code received a higher submission score did not explain it better. Over all 597 first sittings,
the correlation between the two scores was $\rho = -0.08$ [$-0.16$, $+0.00$]. In the introductory
course it was $+0.01$ [$-0.15$, $+0.18$]. In the operating systems course it was slightly negative,
$-0.10$ [$-0.19$, $-0.01$], in line with~\citeself, and corresponds to about 1\% of the variance
of the ranks. No assignment showed a positive correlation above $0.01$ (Table~\ref{tab:sample}). A teacher who
reads a high submission score therefore learns little from it about how well the student can explain the code.

Three features of the scores could have hidden a positive relation. We checked them over the two courses together, and
none of them did. The first is that many
submission scores are high, which leaves little room for differences among them. Without the submissions that had the
highest score in their assignment, the correlation was still $-0.08$ [$-0.16$, $-0.00$], and among
submissions below 90 points it was $-0.04$. Allowing the relation to be curved did not reveal one either (cubic
trend, $p = .30$). The second is that an LLM scored the submissions. Two of the operating systems assignments also
had automated tests, and the test score was no better related to the oral score ($-0.08$ [$-0.30$,
$+0.13$], $n = 83$, and $+0.05$ [$-0.12$, $+0.21$], $n = 162$). More than half of the
students had full marks on these tests, so this check is weaker than the first. The third is that the
Examiner scored the answers. When outside judges scored them again, the correlation was $-0.04$ with the
comment-stripped code and $-0.01$ with the question only (Section~\ref{sec:results:rescore}).
In the introductory course alone, these two correlations were $+0.10$ [$-0.07$, $+0.27$] and
$+0.12$ [$-0.05$, $+0.28$], small and with intervals that include zero.

The two scores could also be unrelated simply because each of them is mostly noise. The operating systems course lets
us check this, because 149 of its students sat consecutive assignments (Table~\ref{tab:crosslag},
\emph{exploratory}). A score that is mostly noise would say little about the same student's score on the next
assignment. Both scores did say something about it. Students with a higher oral score on one assignment tended to have
a higher oral score on the next ($+0.31$), and the same held for the submission score ($+0.39$). Across the
two scores there was no such relation. The submission score did not predict the next oral score ($+0.03$), and the
oral score did not predict the next submission score ($-0.05$).

For a teacher who wants to know how well a student will explain the next assignment, the current oral score is therefore
informative and the submission score is not. The relation between consecutive oral scores does not arise merely because
some students write more than others. In a model of the next oral score, the coefficient of the current one was
$+0.34$, and $+0.30$ after adjusting for the length of the answers. Nor does the relation depend on the
Examiner's marking, since the comment-stripped re-score also predicted its own value on the next assignment
($+0.39$).

\begin{table}[t]
\caption{Which score predicts which on the next assignment (operating systems course, 150 consecutive
pairs, 149 students). Spearman $\rho$, scores standardized within assignment. 95\% student-cluster bootstrap
intervals. Exploratory.}
\label{tab:crosslag}
\small
\begin{tabular}{lrr}
\toprule
This assignment & Next oral score & Next submission score \\
\midrule
Oral score & $+0.31$ [$+0.15$, $+0.45$] & $-0.05$ [$-0.21$, $+0.11$] \\
Submission score & $+0.03$ [$-0.11$, $+0.20$] & $+0.39$ [$+0.25$, $+0.54$] \\
\bottomrule
\end{tabular}
\end{table}

\subsection{Near-copies before and after generative AI}
\label{sec:results:copying}
Copying a classmate's code was the classic way to hand in working code that one cannot explain. If it were still
common, it could be the reason why the submission score says nothing about the explanation. We therefore asked how
common near-copies are now (Table~\ref{tab:copying}, \emph{exploratory}). In the operating systems course they have
become rare. In 2021, before ChatGPT, the teaching assistant used MOSS~\cite{schleimer2003} and flagged 34 of the
272 students (12.5\% [9.1, 17.0]) for a near-copy of another student's code. In 2026, MOSS found
no near-copy among 252 students (0\% [0.0, 1.5]), and the fingerprints of our first instrument
found two students (0.8\% [0.2, 2.8]). This is in line with a report from another
course~\cite{claver2026}. In the introductory course the fingerprints found none.

In both years a near-copy means a similarity of 90\% or more. We ran MOSS on the 2026 submissions with the default
settings, which were also the settings used in 2021, as the teaching assistant of that year confirmed. With a threshold
of 80\% it found two students, who had submitted similar code to each other. Our fingerprints
follow the same method, and count the share of the smaller program's fingerprints that are also found in the other
program (their \emph{fingerprint containment}). They remove less shared code than MOSS, which ignores any passage that
appears in more than ten programs, so they find near-copies more easily. Even when we removed no shared code at all,
only 4.8\% of the students reached 90\%. The assignments of the two years were of the same kind and difficulty,
and students worked on them at home. The teaching assistant's judgment and the number of assignments checked may still
have made a difference, so we compare only the order of magnitude.

Near-copies this rare cannot explain why the submission score did not track the students' explanations.
Submissions can still resemble each other to different degrees, and the next subsection asks whether that resemblance
tells anything about the explanations.

\begin{table}[t]
\caption{Near-copies in the operating systems course before and after generative AI, and in the introductory course:
share of students with at least one submission whose similarity to another submission to the same assignment reaches the
given value. 2021: students flagged by the teaching assistant with MOSS (course records). Fingerprints: containment,
after removing fingerprints shared by more than half of an assignment's submissions. The 2026 rows include all students
with a submission in the export, graded or not. Wilson 95\% intervals.}
\label{tab:copying}
\small
\begin{tabular}{lrrrr}
\toprule
Course & Students & $\geq 0.9$ & $\geq 0.8$ & $\geq 0.7$ \\
\midrule
Operating systems, 2021 (MOSS) & 272 & 12.5\% [9.1, 17.0] & & \\
Operating systems, 2026 (MOSS) & 252 & 0.0\% [0.0, 1.5] & 0.8\% & 0.8\% \\
Operating systems, 2026 (fingerprints) & 252 & 0.8\% [0.2, 2.8] & 1.6\% & 5.6\% \\
Introductory CS, 2026 (fingerprints) & 129 & 0\% & 0\% & 0\% \\
\bottomrule
\end{tabular}
\end{table}

\subsection{Similarity to peers and AI solutions: five instruments, compared}
\label{sec:results:instruments}
Near-copies are rare, but submissions still resemble other code to different degrees. Does this resemblance go with
weaker explanations? Table~\ref{tab:instruments} relates each of the five instruments to the oral score. Four of them
give the same answer. Explanations were weaker when the code was more similar to a classmate's ($-0.17$), more
similar to an AI solution ($-0.15$), more AI-styled ($-0.14$), or shared more fingerprints with another
submission ($-0.11$). All four relations are significant after Holm's correction, and
Appendix~\ref{app:byassignment} gives them by assignment. The four instruments are also
related to each other (correlations between $+0.25$ and $+0.72$, Figure~\ref{fig:corr}) and are partly built
from the same information (Appendix~\ref{app:more}), so we read them as one finding measured in four ways. The fifth
instrument, the counted marker index, is almost unrelated to the others and gave no consistent answer. It went with
weaker explanations in the introductory course ($-0.20$), where it rests on two features only, but not in the
operating systems course ($+0.08$).

We checked two other explanations for this finding. The first is that a small number of very similar submissions
produces it. This is
not the case. Without the 129 submissions whose fingerprint similarity to a classmate's was at least 0.3, the four
relations were about the same ($-0.19$, $-0.15$, $-0.17$ and $-0.16$, in the order above). The
second is that it comes from the way the Examiner marked the answers. To check this, we used the scores that outside
judges gave to the same answers, with the comment-stripped code and with the question only. Three of the four relations
hardly changed: similarity to the nearest peer ($-0.15$ and $-0.16$), similarity to the nearest AI
solution ($-0.14$ and $-0.14$) and fingerprint similarity ($-0.11$ and $-0.12$). The fourth, the
relation of the AI-style rating, became weaker, and we return to it in Section~\ref{sec:results:rescore}.

A teacher would not notice these weaker explanations from the submission score. On the contrary, the more a submission
resembled other code or read as AI-generated, the higher its submission score tended to be (correlations between
$+0.26$ and $+0.54$). This is the code for which the two scores differ most.

\FigCorr

\begin{table}[t]
\caption{Each instrument against the oral score, all graded first sittings. Spearman $\rho$, with the instrument and the
oral score standardized within assignment. 95\% student-cluster bootstrap intervals. One-sided student-block permutation
tests, Holm-adjusted across the five instruments.}
\label{tab:instruments}
\small
\begin{tabular}{lrrrr}
\toprule
Instrument & $n$ & $\rho$ & 95\% interval & Holm $p$ \\
\midrule
1. Fingerprint similarity to peers & 597 & $-0.112$ & [$-0.19$, $-0.03$] & .011 \\
2. LLM similarity to the nearest peer & 597 & $-0.173$ & [$-0.26$, $-0.10$] & $<.001$ \\
3. LLM similarity to the nearest AI reference & 594 & $-0.149$ & [$-0.23$, $-0.07$] & $<.001$ \\
4. Counted AI-marker index & 597 & $+0.017$ & [$-0.06$, $+0.10$] & .60 \\
5. AI-style rating & 597 & $-0.144$ & [$-0.23$, $-0.06$] & $<.001$ \\
\bottomrule
\end{tabular}
\end{table}

Our hypotheses concern only one of these instruments, the AI-style rating, because it was the one most clearly related to
the oral score in the exploration part (Section~\ref{sec:method:hyp}). The similarity instruments showed almost no
relation there. On the test part, however, they were related to the oral score at least as strongly as the rating
($-0.24$ for the nearest peer, $-0.18$ for the nearest AI solution and $-0.15$ for fingerprints,
against $-0.12$). Similarity to other code therefore tells about as much about the explanations as AI style
does. The next subsection reports the tests of the hypotheses on the rating.

\subsection{AI-styled code: the confirmatory tests}
\label{sec:results:h}
Both confirmatory hypotheses were supported on the test part (Table~\ref{tab:hyp}). Submissions that were rated as more
AI-styled were explained less well (H1, $\rho = -0.120$, $p = .010$). The difference is easier to see at the
two ends of the rating. In the most AI-styled quarter, 44\% of the sittings were in the bottom quarter of oral
scores, against 22\% in the least AI-styled quarter (H2, a difference of 22.1 percentage points,
$p = .002$). Both $p$-values include Holm's correction. H3, which is exploratory, pointed the same way: the
submission score minus the oral score was 14.8 points larger in the most AI-styled quarter than in the least
[10.5, 19.5]. Section~\ref{sec:results:gap} separates this difference into its two parts.

\begin{table}[t]
\caption{Hypotheses H1--H3 for the AI-style rating. H1: Spearman $\rho$ with the oral score. H2: share of sittings in
the bottom oral quarter, most minus least AI-styled quarter (percentage points). H3: submission minus oral score, most
minus least AI-styled quarter (points). Its two parts are in Table~\ref{tab:parts}. 95\% student-cluster bootstrap
intervals. One-sided student-block permutation $p$ (10{,}000 permutations, before Holm's correction). Confirmatory tests
in bold. All other entries are estimates.}
\label{tab:hyp}
\small
\begin{tabular}{@{}lll@{}}
\toprule
 & Test part ($n = 411$) & All data ($n = 597$) \\
\midrule
H1 ($\rho$) & {\boldmath\bfseries$-0.120$ [$-0.22$, $-0.02$], $p = .010$} & $-0.144$ [$-0.23$, $-0.06$], $p < .001$ \\
H2 (pp) & {\boldmath\bfseries$+22.1$ [$9.1$, $35.6$], $p = .001$} & $+19.6$ [$8.5$, $29.9$], $p < .001$ \\
H3 (points) & $+14.8$ [$10.5$, $19.5$], $p < .001$ & $+13.9$ [$10.3$, $17.3$], $p < .001$ \\
\bottomrule
\end{tabular}
\end{table}

H1 passed the three checks described in Section~\ref{sec:method:analysis}. The relation was negative in each of the four
assignments and in both courses (Appendix~\ref{app:byassignment} and Table~\ref{tab:course}). It remained when each
student was given their own level of oral score ($-0.14$ [$-0.22$, $-0.06$] in standard deviations),
and when extended time and the date of the examination were also taken into account ($-0.12$). It did not depend on
how we analyzed the data either, since it ranged between $-0.19$ and $-0.11$ over the 36 versions of
the analysis.

The relation describes groups of students and does not apply to any one of them specifically, since the rating accounts
for about 2\% of the variance of the ranks of the oral score. The weaker explanations were found mainly among the
most AI-styled submissions: over ten equal groups from the least to the most AI-styled, the mean oral score showed no
trend in the first seven and was lowest in the last three. The relation appeared between students, and the data cannot
show whether it also holds within one student from one assignment to the next (Appendix~\ref{app:more}). It also depends
in part on who scored the answers.
With the scores of the outside judges it was weaker, and H1 was no longer significant on the test part
($\rho = -0.080$, $p = .062$ with the comment-stripped code, and $\rho = -0.044$, $p = .195$ with
the question only, Appendix~\ref{app:rescore}). Section~\ref{sec:results:rescore} looks at where this difference comes
from.

\subsection{Higher submission scores and weaker explanations}
\label{sec:results:gap}
H3 combines two things: how the code was scored, and how it was explained. Table~\ref{tab:parts} separates them.
AI-styled code was scored higher, with a mean submission score of 90.2 in the most AI-styled quarter against
81.7 in the least. It was also explained less well, with a mean oral score of 77.9 against 83.3. Of the
difference of 13.9 points between the two quarters, 8.5 therefore came from the submission score and
5.4 from the oral score. Both parts were also present on the test part (9.4 and 5.4 points). With the
scores of the outside judges the second part was smaller, but it did not disappear. It was 0.45 of a standard
deviation in the oral score, 0.33 with the comment-stripped code and 0.28 with the question only.

\begin{table}[t]
\caption{Submission score minus oral score (H3), split into its two parts: most minus least AI-styled quarter. Points
for the official scores. Standard deviations, within assignment, for the oral score and the two re-scores. Differences
are computed before rounding. 95\% student-cluster bootstrap intervals. One-sided student-block permutation $p$
(5{,}000 permutations) for the submission part ($>0$) and for the oral and re-score parts ($<0$).}
\label{tab:parts}
\small
\setlength{\tabcolsep}{4pt}
\begin{tabular}{@{}lll@{}}
\toprule
 & All data ($n = 597$) & Test part ($n = 411$) \\
\midrule
Submission score (points) & $+8.5$ [$6.6$, $10.4$], $p < .001$ & $+9.4$ [$7.1$, $11.7$], $p < .001$ \\
Oral score (points) & $-5.4$ [$-8.5$, $-2.3$], $p < .001$ & $-5.4$ [$-9.3$, $-1.4$], $p = .001$ \\
Oral score (SD) & $-0.45$ & $-0.44$ \\
Comment-stripped re-score (SD) & $-0.33$ [$-0.57$, $-0.09$], $p = .003$ & $-0.33$ [$-0.64$, $-0.02$], $p = .017$ \\
Question-only re-score (SD) & $-0.28$ [$-0.53$, $-0.02$], $p = .012$ & $-0.24$ [$-0.56$, $+0.09$], $p = .057$ \\
\bottomrule
\end{tabular}
\end{table}

The first part concerns the LLM that scored the submissions. It may have given credit for the same style that the rating
measures. It may also have been right, because polished code is often more complete and more correct. Our data cannot
separate the two.

The two parts together mean that a good submission score can hide a weak explanation. Consider only the submissions that
scored at or above the median of their assignment. In the least AI-styled quarter, 18\% of them had an oral score
in the bottom quarter. In the most AI-styled quarter it was 40\%, a difference of 22.5 percentage points
[7.9, 36.1]. With the outside judges, using the bottom quarter of their own scores, the difference was
16.0 percentage points [0.0, 30.1] for the
comment-stripped code and 24.4 [10.7, 36.6] for the question only. A teacher who sees only the
submission scores would treat these two groups alike.

\subsection{The same problem in a course that forbade AI}
\label{sec:results:policy}
\FigGap

The submission score was no better a guide in the course that forbade AI. There too, a higher submission score did not
go with a better explanation ($\rho = +0.01$). Figure~\ref{fig:gap} shows the pattern behind this. In both
courses, the submission score rises from the least to the most AI-styled quarter. The oral score does not rise with it,
and it is lowest in the most AI-styled quarter. The two scores therefore move apart in nearly the same way in both
courses, by 16.6 points in the introductory course and 13.2 in the operating systems course
(Table~\ref{tab:policy}). This happened although far fewer submissions in the introductory course read as AI-styled: the
Code Reviewer placed 13\% of them at style level 2 or 3, against 67\% in the operating systems course.

What differed was the clearest sign of a weak explanation. In the introductory course it was similarity to a
classmate's code
(Table~\ref{tab:course}). Both instruments that measure it showed this, fingerprints ($-0.23$) and similarity to
the nearest peer ($-0.21$), and the outside judges gave nearly the same values ($-0.19$ to
$-0.23$). Similarity to an AI solution had a weaker relation ($-0.12$), and none was left among submissions
equally similar to classmates' code ($+0.07$ [$-0.12$, $+0.26$]). One reading is that where AI was not
allowed, some students relied on one another and handed in solutions that they did not fully understand. This would mean
sharing ideas and parts of solutions, since no submission in this course was a near-copy
(Section~\ref{sec:results:copying}). Some students may also have used the same AI tools despite the ban, and our data
cannot tell the two apart.

The AI-style rating was a less reliable sign in this course. With the oral score, weak explanations were more frequent
in the most AI-styled quarter than in the least (18.8 percentage points, $p = .06$), but with the outside
judges they were not ($-9.4$ and $-6.2$, Appendix~\ref{app:rescore}). The 17 submissions that the
Code Reviewer placed at style level 2 or 3 were explained less well than the rest by every score. They were 15.7
points lower on the oral score
[5.7, 26.8], and about 0.9 of a standard deviation lower with the outside judges (\emph{exploratory}).

The lesson for teachers is that forbidding AI is not a reason to assume that a good submission was understood. The two
courses also differ in level, task and students, so we cannot say what effect the ban itself had. In both of them,
however, finding out whether students could explain their code required asking them.

\begin{table}[t]
\caption{Submission score minus oral score (points) in the most and the least AI-styled quarters of each course, the
difference between them, and its two parts. 95\% student-cluster bootstrap intervals. Appendix~\ref{app:more} compares
the two courses on a common scale.}
\label{tab:policy}
\small
\setlength{\tabcolsep}{4pt}
\begin{tabular}{@{}lll@{}}
\toprule
 & Introductory, AI forbidden & Operating systems, AI permitted \\
 & ($n = 128$) & ($n = 469$) \\
\midrule
Most AI-styled quarter & $+17.2$ [$10.7$, $24.5$] & $+11.0$ [$8.0$, $14.1$] \\
Least AI-styled quarter & $+0.7$ [$-3.6$, $4.8$] & $-2.2$ [$-4.8$, $0.4$] \\
Difference & $+16.6$ [$8.6$, $25.2$] & $+13.2$ [$9.1$, $17.3$] \\
\quad From the submission score & $+10.8$ [$6.3$, $16.0$] & $+7.9$ [$5.8$, $9.9$] \\
\quad From the oral score & $-5.7$ [$-13.9$, $1.1$] & $-5.3$ [$-8.8$, $-1.9$] \\
\bottomrule
\end{tabular}
\end{table}

\begin{table}[t]
\caption{Each instrument against three scores of the same answers, by course: the oral score, the comment-stripped
re-score and the question-only re-score (Spearman $\rho$, $z$ within assignment). The 95\% student-cluster bootstrap
intervals are about $\pm$0.17 in the introductory course and $\pm$0.10 in the operating systems course. The
changes from the oral score to either re-score are within $\pm$0.09 for every instrument. Three sittings have no
value for the nearest AI reference. Exploratory.}
\label{tab:course}
\small
\setlength{\tabcolsep}{4pt}
\begin{tabular}{lrrrrrr}
\toprule
 & \multicolumn{3}{c}{Introductory ($n = 128$)} & \multicolumn{3}{c}{Operating systems ($n = 469$)} \\
Instrument & Oral & Stripped & Question-only & Oral & Stripped & Question-only \\
\midrule
Fingerprints & $-0.23$ & $-0.21$ & $-0.23$ & $-0.07$ & $-0.08$ & $-0.09$ \\
LLM nearest peer & $-0.21$ & $-0.20$ & $-0.19$ & $-0.16$ & $-0.14$ & $-0.15$ \\
LLM nearest AI reference & $-0.12$ & $-0.11$ & $-0.11$ & $-0.16$ & $-0.15$ & $-0.15$ \\
Counted marker index & $-0.20$ & $-0.14$ & $-0.13$ & $+0.08$ & $+0.12$ & $+0.11$ \\
AI-style rating & $-0.08$ & $+0.00$ & $+0.00$ & $-0.16$ & $-0.12$ & $-0.09$ \\
Code Reviewer style level & $-0.18$ & $-0.14$ & $-0.13$ & $-0.18$ & $-0.12$ & $-0.10$ \\
\bottomrule
\end{tabular}
\end{table}

\subsection{Where the relation with AI style comes from}
\label{sec:results:rescore}
\label{sec:results:chain}
Sections~\ref{sec:results:instruments} and~\ref{sec:results:h} showed that the relation between the AI-style rating and
the explanations becomes weaker when outside judges score the answers. This section asks why. The short answer is that
part of the relation is also found by the outside judges, and part of it is found only by the Examiner, who had read the
full code.
All analyses in this section are \emph{exploratory}.

The relation was already there when the Examiner marked the answers, and the later steps of the grading did not add to
it. For each standard deviation of AI style, the Examiner's marks were lower by 0.10 of a standard deviation
[0.04, 0.16]. This was also true of the first question, which had the same difficulty for everyone
(0.11 [0.04, 0.18]). AI-styled code did not receive harder or longer questions, and the relation
stayed the same among answers on the same topic and after adjusting for their length. The Grader raised about a quarter
of the marks, about equally often in every AI-style quarter. The style assessment that the Grader saw in the operating
systems course cannot be the only source either. In the introductory course the Grader never saw it, and the system's own
style level had the same relation to the oral score in both courses ($-0.18$, Table~\ref{tab:course}).
Appendix~\ref{app:more} gives the details of these checks.

The outside judges largely agreed with the Examiner. Their scores correlated .83 with the Examiner's marks when
they saw the comment-stripped code, and .82 when they saw only the question. Table~\ref{tab:chain} shows where they
differed. The rating had the same relation to the official oral score, to the Grader's marks and to the Examiner's marks
(between $-0.142$ and $-0.150$). With the outside judges it dropped to $-0.084$ and $-0.068$. The
drop from the Examiner to the comment-stripped judges was 0.067 [0.018, 0.110].

\begin{table}[t]
\caption{The AI-style rating against every score of the same answers: 1,639 answers in 588 sittings. These
are the answers that have all the scores, after we set apart non-answers, switched questions and answers that led the
Examiner to a flaw in the code. The scores of a sitting are means over these answers, except the official oral score,
which is the system's
own. The last two rows are the scores of the outside judges. H2 in percentage points. Q4$-$Q1: mean difference between
the most and the least AI-styled quarter, in standard deviations. Base rate: share of all sittings in the bottom quarter
of the score. 95\% student-cluster bootstrap intervals.}
\label{tab:chain}
\small
\setlength{\tabcolsep}{4pt}
\begin{tabular}{@{}lrrrr@{}}
\toprule
Score & H1 $\rho$ & H2 (pp) & Q4$-$Q1 (SD) & Base rate \\
\midrule
Oral score & $-0.142$ [$-0.23$, $-0.05$] & +17.8 [7.9, 28.7] & $-0.48$ [$-0.75$, $-0.23$] & 27.4\% \\
Grader's marks & $-0.146$ [$-0.23$, $-0.06$] & +20.5 [10.1, 31.2] & $-0.50$ [$-0.74$, $-0.27$] & 28.7\% \\
Examiner's marks & $-0.150$ [$-0.23$, $-0.07$] & +20.6 [10.0, 31.5] & $-0.53$ [$-0.77$, $-0.29$] & 34.2\% \\
Comment-stripped & $-0.084$ [$-0.17$, $-0.00$] & +11.7 [1.2, 23.1] & $-0.35$ [$-0.61$, $-0.12$] & 28.2\% \\
Question-only & $-0.068$ [$-0.15$, $+0.02$] & +8.4 [$-2.9$, 19.6] & $-0.30$ [$-0.56$, $-0.06$] & 30.3\% \\
\bottomrule
\end{tabular}
\end{table}

There are two possible reasons for this drop. The Examiner knew the whole program, so it may have noticed weaknesses
that the judges could not see. It may also have reacted to the style of the code. Judging after every answer whether the
student wrote the code may have made such a reaction more likely. If knowing the program were the whole
reason, judges who saw the code without its comments should have come close to the Examiner. In the analysis of single
answers (Appendix~\ref{app:more}), they came 21\% of the way from the question-only judges to the Examiner, but
this estimate is too imprecise to decide [$-26\%$, 64\%]. The kind of question tells us more. On
questions about the flow of the student's own code and about edge cases (486 answers), the Examiner and the outside
judges gave nearly the same results: the marks fell by 0.22 to 0.23 and by 0.15 to 0.16 of a
standard deviation
for each standard deviation of AI style. The Examiner differed from the judges on other questions, mainly those about
interfaces (Appendix~\ref{app:more}). Whoever scores the answers, then, students with AI-styled code had more difficulty
explaining how their own code runs and what it does in edge cases.

\section{Discussion}
\label{sec:discussion}

Can submitted code tell whether its author can explain it? In the two courses we studied, its score cannot. A check for
copies cannot either, because near-copies have almost disappeared. What the code still shows is how much it resembles
other code or reads as AI-generated. This does go with weaker explanations, but only slightly, and only for groups of
students.

\subsection{What the results mean for teaching and assessment}
\label{sec:discussion:meaning}

\paragraph{The submission score does not speak for its author.}
Earlier work found students who could not explain programs that passed every test~\cite{lehtinen2021,lehtinen2023}. Our
results show that the problem is not limited to a few such students. In both courses, the score was no guide to how well
students explained their code. Noise in the scores is unlikely to be the whole explanation, since in the operating
systems course each score was moderately stable from one assignment to the next. In the terms of argument-based
validity~\cite{kane2013}, grading take-home code assumes a step from the product to what the student can do. For
explaining the submitted code, that step did not hold in either course. A course that wants its students to be able to
explain their code should therefore assess this directly, and report it separately from the correctness of the program.
This does not require an LLM: a short interview about lines of the student's own code~\cite{kannam2025} serves the same
purpose.

\paragraph{The old warning sign has almost disappeared, and new ones can guide the teacher's attention.}
A near-copy used to be a clear sign that a student might not know the submitted code. The same detector that
flagged one student in eight in 2021 found none in 2026, so a clean copy check is no longer reassuring. What remains is
resemblance of degree. Submissions that were closer to a classmate's code or to an AI solution were explained less well,
whoever scored the answers. To our knowledge, this has not been tested before. One possible reason is that such code is
a typical solution. AI models converge on similar designs~\cite{pang2024}, and a student who hands in a typical solution
may have made fewer of its decisions. For a teacher, signals of this kind are useful as a starting point. They show
where in a class the gap between code and explanation is likely to be wider, and they can help decide whom to talk to
first. Examining the most AI-styled quarter of a class, for example, would reach 36\% of the weakest explanations,
against 25\% for a quarter chosen at random. The conversation with the student then provides the evidence that the
code cannot give.

\paragraph{The score is most misleading for the code that looks best.}
The most AI-styled submissions received the highest scores and the weakest explanations. Among submissions with a good
score, weak explanations were more than twice as common in the most AI-styled quarter as in the least. A teacher who
relies on the score would be most confident where weak explanations were most common. The style may itself have raised
the scores, since LLM judges can favor text written by LLMs~\cite{laurito2025} and react to superficial features of
code~\cite{moon2026}, or the polished code may
simply have been better. For the teacher the result is the same. The weaker explanations fit experiments in which
relying on AI left people with less understanding~\cite{bastani2025,shen2026}. Our data cannot show that AI use caused
them, because students who find the material hard may also turn to AI more~\cite{margulieux2024}. A high score is
therefore not a reason to skip the conversation.

\paragraph{A ban on AI is not evidence of understanding.}
Some students use AI also where it is forbidden~\cite{paw2025,chirikov2026science}. In the course that forbade it, far
fewer submissions read as AI-styled, and yet the submission score was no better a guide. The clearest sign of a weaker
explanation was now similarity to a classmate's code. This supports the view that the response to generative AI should
center on valid
evidence of learning~\cite{dawson2024}, and that rules about use alone create an illusion of control~\cite{corbin2025}.
Rather than telling the teacher who understood, a ban may only change where students get help.

\paragraph{Who scores the explanation matters, and so does what is asked.}
When an LLM runs the examination, the examiner needs checking too. The similarity results stayed the same when outside
judges scored the answers, but part of the AI-style result did not. An examiner that has read the code may judge an
answer better, or may be influenced by how the code looks. Studies and courses that use such examiners should therefore
have a sample of the answers scored again by a judge that has not seen the code. The choice of questions matters as
well. On questions about how the student's own code runs and what it does in edge cases, the scorer made little
difference, which makes them a good place to start. Three questions were enough to compare groups of students. A course
that gives
the examination a large weight in individual grades, as these courses did, should ask more. If all questions measured
the same ability, about 12 would be needed for their mean mark to reach a reliability of .70, which is commonly
taken as the minimum
(Appendix~\ref{app:more}).

\subsection{Scope and limitations}
\label{sec:limitations}

Our conclusions concern groups of students in two courses. This section describes what supports them and how far they
extend.

\paragraph{The measure of explanation.}
The oral score comes from three typed answers scored by an LLM, so we examined whether it can carry our conclusions. The
questions were about specific lines of the student's own code. LLM judges from two providers, who saw no marks, agreed
closely with the Examiner (.83 and .82). The score is related to students' grade point average~\citeself{}
and to their oral score on the next assignment. Adjusting for the length of the answers and for extended time changed
the size of the relations slightly, and left their direction and our conclusions unchanged. A single examination is a
modest measure of one student, but our conclusions rest on hundreds of examinations. If students with higher submission
scores did explain their code better, a modest measure would make this relation look weaker, but a clear relation should
still be visible over so many examinations. We found none.

\paragraph{The signals taken from the code.}
The instruments describe code, and we draw no conclusion from them about who wrote it. Every LLM judgment was averaged
over two models, and four instruments pointed in the same direction, one of which uses no LLM at all. The submission
score was also given by an LLM, and the main result held with automated tests on two assignments. The comparison with
2021 concerns near-copies, since programs written by a language model may escape a plagiarism
detector~\cite{biderman2022}.

\paragraph{What the conclusions cover.}
We asked whether the submission score shows who can explain the code. The study was not designed to find out why it does
not, and so it cannot tell whether relying on AI weakens understanding or whether students who understand less rely on
AI more. The two courses belong to one institution, but they differ in level, programming language and AI policy, and
the submission score showed no clear positive relation to the oral score in any of the four assignments
(Table~\ref{tab:sample}). Courses with other kinds of
assignments, or with human markers, will show how far it extends.

\section{Conclusion}
\label{sec:conclusion}
In two programming courses, one that permitted AI and one that forbade it, the score of a submission did not show how
well its author could explain the code. Near-copies of a classmate's code, once a clear warning sign, are now rare in
both courses. Code that resembled other code or read as AI-generated was explained less well, and yet it tended to
receive higher scores. Such signs can show a teacher where to look, but whether the code was understood can be learned
only from the student. A short examination on the student's own code provides this evidence. Examining every student
used to be impractical in a large course, and an LLM examiner makes it possible~\citewithself{ipeirotis2026}.

\section*{Declaration of generative AI and AI-assisted technologies in the manuscript preparation process}

During the preparation of this work, the authors used Claude (Anthropic) to assist with the implementation of the
analysis scripts and the drafting and refinement of the manuscript. The tool also served as an additional cross-check of
the reported numbers and references. After using this tool, the authors reviewed and edited the content as needed and
take full responsibility for the content of the published article.

\bibliographystyle{ACM-Reference-Format}
\bibliography{refs}

\appendix
\section{Results by assignment}
\label{app:byassignment}

This appendix shows that the main results do not come from a single assignment. Table~\ref{tab:app:instruments} relates
each instrument to the oral score in each assignment. Similarity to the nearest peer, similarity to the nearest AI
solution and the AI-style rating were negatively related to it in all four. The relation of fingerprint similarity came
mainly from the Bash assignment and the introductory course. The counted marker index went with weaker explanations only
in the introductory course. Table~\ref{tab:app:hyp} gives the three hypotheses. All of them pointed in the expected
direction in every assignment. The relation in H1 and H2 is statistically clear in the second and third operating systems
assignments, which have the most sittings. In the Bash assignment and the introductory course it is of the same sign, but
with fewer sittings the intervals also include zero. The difference in H3 is clear in all four assignments. Part of it
comes from the submission score, which was higher for AI-styled code.

\begin{table}[h]
\caption{Each instrument against the oral score, by assignment. Spearman $\rho$, with both standardized within
assignment. Three sittings have no value for the nearest AI reference.}
\label{tab:app:instruments}
\small
\begin{tabular}{lrrrrrr}
\toprule
Assignment & $n$ & Fingerprints & LLM peer & LLM AI ref. & Markers & AI style \\
\midrule
Operating systems, 1 & 80 & $-0.21$ & $-0.33$ & $-0.24$ & $+0.12$ & $-0.07$ \\
Operating systems, 2 & 165 & $-0.01$ & $-0.12$ & $-0.16$ & $+0.07$ & $-0.21$ \\
Operating systems, 3 & 224 & $-0.05$ & $-0.15$ & $-0.12$ & $+0.07$ & $-0.17$ \\
Introductory CS & 128 & $-0.23$ & $-0.21$ & $-0.12$ & $-0.20$ & $-0.08$ \\
\midrule
All & 597 & $-0.11$ & $-0.17$ & $-0.15$ & $+0.02$ & $-0.14$ \\
\bottomrule
\end{tabular}
\end{table}

\begin{table}[h]
\caption{The three hypotheses on the AI-style rating, by assignment. H1: Spearman $\rho$ with the oral score. H2: share of
sittings in the bottom oral quarter, most minus least AI-styled quarter (percentage points). H3: submission minus oral
score, most minus least AI-styled quarter (points). 95\% student-cluster bootstrap intervals.}
\label{tab:app:hyp}
\small
\begin{tabular}{lrrrr}
\toprule
Assignment & $n$ & H1 $\rho$ & H2 (pp) & H3 (points) \\
\midrule
Operating systems, 1 & 80 & $-0.07$ [$-0.30$, $+0.17$] & +20.0 [$-9.3$, 48.2] & +13.8 [5.0, 22.8] \\
Operating systems, 2 & 165 & $-0.21$ [$-0.36$, $-0.05$] & +22.4 [3.1, 41.8] & +10.9 [3.9, 17.5] \\
Operating systems, 3 & 224 & $-0.17$ [$-0.29$, $-0.05$] & +17.9 [1.3, 35.2] & +14.8 [10.6, 19.4] \\
Introductory CS & 128 & $-0.08$ [$-0.25$, $+0.09$] & +18.8 [$-1.5$, 40.4] & +16.6 [8.6, 25.2] \\
\bottomrule
\end{tabular}
\end{table}

\clearpage

\section{Re-scored answers}
\label{app:rescore}

This appendix gives the results of the AI-style rating with the scores of the outside judges
(Section~\ref{sec:method:rescore}). Table~\ref{tab:app:rescore} repeats the tests of H1 and H2 with each score. Over all
data, on the test part and in the operating systems course, the relation kept its direction with every score and was
weaker with the outside judges. In the introductory course none of the results in the table is significant. With the
outside judges H1 was about zero, and H2 pointed in the opposite direction. This course has 128 sittings, about a
quarter of the number in the operating systems course, so the intervals of H1 are wide (about $\pm$0.17). With
every score they include zero, and they also include the value found in the operating systems course. The data therefore
do not show whether the relation is absent in the introductory course or only too weak to detect with this number of
sittings. Table~\ref{tab:app:rescore:q} shows the mean scores and the share of weak explanations in each AI-style
quarter, over all data. With every score, weak explanations were most common in the most AI-styled quarter.

\begin{table}[h]
\caption{The AI-style rating against three scores of the same answers: the oral score, the comment-stripped re-score and
the question-only re-score. H1: Spearman $\rho$ with the rating. H2: share of sittings in the bottom quarter of that
score, most minus least AI-styled quarter (percentage points). One-sided student-block permutation $p$, before Holm's
correction.}
\label{tab:app:rescore}
\small
\begin{tabular}{llrrrr}
\toprule
Set & Score & H1 $\rho$ & $p$ & H2 (pp) & $p$ \\
\midrule
All data & Oral score & $-0.144$ & $<.001$ & $+19.6$ & $<.001$ \\
($n = 597$) & Comment-stripped & $-0.090$ & $.019$ & $+12.2$ & $.012$ \\
 & Question-only & $-0.072$ & $.052$ & $+10.9$ & $.024$ \\
\addlinespace
Test part & Oral score & $-0.120$ & $.010$ & $+22.1$ & $.001$ \\
($n = 411$) & Comment-stripped & $-0.080$ & $.062$ & $+11.4$ & $.045$ \\
 & Question-only & $-0.044$ & $.195$ & $+7.3$ & $.159$ \\
\addlinespace
Introductory & Oral score & $-0.083$ & $.183$ & $+18.8$ & $.056$ \\
($n = 128$) & Comment-stripped & $+0.004$ & $.514$ & $-9.4$ & $.824$ \\
 & Question-only & $+0.002$ & $.513$ & $-6.2$ & $.756$ \\
\addlinespace
Operating systems & Oral score & $-0.161$ & $<.001$ & $+19.8$ & $.001$ \\
($n = 469$) & Comment-stripped & $-0.117$ & $.010$ & $+18.1$ & $.002$ \\
 & Question-only & $-0.094$ & $.034$ & $+15.6$ & $.007$ \\
\bottomrule
\end{tabular}
\end{table}

\begin{table}[h]
\caption{Mean scores (standardized within assignment), and weak explanations, by AI-style quarter, all data. Weak
explanations: of the sittings in each AI-style quarter, the percentage whose score is in the bottom quarter of that score.
If AI style made no difference, every row would be close to the share in all sittings: 27.1\% (oral), 28.0\%
(comment-stripped) and 27.8\% (question-only). These shares exceed 25\% because tied scores are kept together.}
\label{tab:app:rescore:q}
\small
\setlength{\tabcolsep}{4pt}
\begin{tabular}{lrrrrrrr}
\toprule
 & \multicolumn{4}{c}{Mean score ($z$)} & \multicolumn{3}{c}{Weak explanations (\%)} \\
\cmidrule(lr){2-5} \cmidrule(lr){6-8}
Quarter & Submission & Oral & Stripped & Question-only & Oral & Stripped & Question-only \\
\midrule
1 (least) & $-0.66$ & $+0.18$ & $+0.13$ & $+0.10$ & 19\% & 23\% & 23\% \\
2 & $-0.11$ & $+0.01$ & $-0.02$ & $+0.01$ & 26\% & 29\% & 28\% \\
3 & $+0.25$ & $+0.09$ & $+0.09$ & $+0.06$ & 24\% & 24\% & 26\% \\
4 (most) & $+0.52$ & $-0.27$ & $-0.20$ & $-0.18$ & 39\% & 36\% & 34\% \\
\bottomrule
\end{tabular}
\end{table}

\clearpage

\section{Additional results}
\label{app:more}
This appendix gives further analyses that the body of the paper refers to. The first two parts concern the instruments,
and what the AI-style rating responds to. The next three describe the relation between AI style and the oral score: its
shape, whether it appears between students or also within one student, and how it compares in the two courses. The last
four concern the examination: the steps of the grading, the kinds of question, the re-scored answers, and the agreement
between the answers of one student. All of these analyses are exploratory.

\paragraph{The instruments.} The four instruments that were related to the oral score share some of their information, so
we do not count them as independent evidence. The two LLM similarity instruments compared each submission with candidates
chosen by fingerprints or by design signatures, and the AI-style rating came from the same call as the design signature.
Still, they do not pick out the same submissions. Of the submissions in the most AI-styled quarter, 29\% were also
in the top quarter on fingerprint similarity, 31\% on similarity to the nearest peer and 38\% on similarity to
the nearest AI solution, where 25\% would be expected by chance.

No instrument was clearly better than the others. The correlation of the AI-style rating with the oral score differed by
$+0.03$ [$-0.06$, $+0.12$] from that of similarity to the nearest peer, by $+0.01$
[$-0.08$, $+0.09$] from that of similarity to the nearest AI solution, and by $-0.03$ [$-0.13$,
$+0.07$] from that of the fingerprints. The mean of the four instruments ($-0.20$) was no better than
similarity to the nearest peer alone (difference $-0.03$ [$-0.08$, $+0.02$]). The way the two LLM
similarity instruments were computed mattered little. With the mean over the candidates in place of the highest value, or
with the ratings of one LLM alone, their correlations with the oral score were between $-0.12$ and $-0.20$.

The four instruments were also related to the submission score: $+0.26$ for fingerprints, $+0.35$ for the
nearest peer, $+0.40$ for the nearest AI solution and $+0.54$ for the AI-style rating. Their correlations with
the difference between the two scores were between $+0.27$ and $+0.46$. On the exploration part, the
similarity instruments had almost no relation to the oral score ($-0.02$ for fingerprints, $+0.00$ for the
nearest peer and $-0.08$ for the nearest AI solution).

\paragraph{What the rating reads.} The AI-style rating responds mainly to the comments in the code. The nine marker scores
that each LLM returned together with the rating explained 87\% of its variance. By far the largest weight went to
polished English comments (0.61 of a standard deviation in the rating for each standard deviation of the marker),
followed by defensive checks everywhere (0.15) and a header comment on every function (0.14). Almost all the
comments were in English (about 99\% of their characters), so the students differed in how polished their comments
were and hardly at all in their language. The length of the code and the submission score together explained 23\% of
the variance. Every marker except unused helper functions rose with the submission score ($\rho$ between .07 and
.47) and fell with the oral score (between $-0.04$ and $-0.12$).

The counted index (instrument 4) looks for features that are more common in AI solutions than in students' code, and it
found few. In every assignment, the AI reference solutions had on average fewer comments, fewer functions with a header
comment and shorter names than the students' submissions. Features that are commonly associated with AI-generated code
were therefore often more typical of the students. This is another reason to treat the AI-style rating as a description
of how the code reads, and to draw no conclusion from it about who wrote the code.

\FigDeciles
\paragraph{The shape of the relation.} Are weaker explanations found mainly for the most AI-styled code, or do
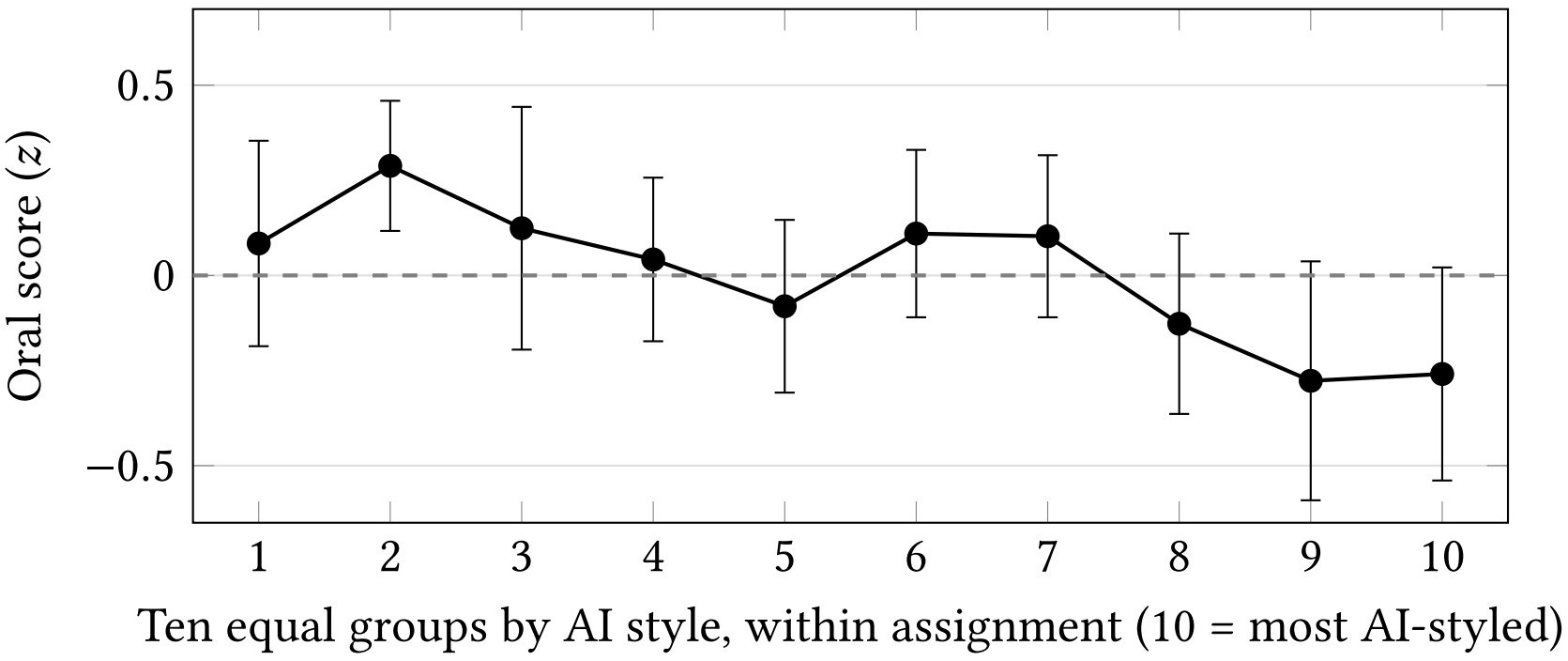
explanations become weaker gradually as the style becomes stronger? Figure~\ref{fig:deciles} shows the mean oral score in
ten equal groups of submissions, from the least to the most AI-styled. Over the first seven groups the mean varied
without a trend (between $-0.08$ and $+0.29$ standard deviations). It was lowest in the last three
($-0.13$, $-0.28$ and $-0.26$). The weaker explanations were thus found mainly among the most AI-styled
submissions. The same pattern appears in the quarters, where only the most AI-styled quarter had a mean clearly below the
average (Table~\ref{tab:app:rescore:q}). We saw this pattern in the data and did not predict it, so the point at which the
drop begins should not be read as a fixed threshold.

\paragraph{Between and within students.} AI-styled code went with weaker explanations. This could mean two things: that
students whose code is more AI-styled explain it less well than other students do, or that the same student explains less
well when their own code is more AI-styled. The 218 students of the operating systems course who sat two or three
assignments let us look at both. The first held. A difference of one standard deviation between the average ratings of two
students went with an oral score lower by 0.16 of a standard deviation [0.04, 0.29]. For the second we
have no clear answer. Within a student, the estimate was smaller and its interval includes zero ($-0.05$
[$-0.20$, $+0.11$]), and the difference between the two estimates is not significant either ($-0.12$
[$-0.31$, $+0.07$]). One reason is that a student's AI style changed little from one assignment to the next
(correlation .60), and almost all of these students sat only two.

\paragraph{The two courses on a common scale.} In the rest of the paper, the most AI-styled quarter is defined separately
in each assignment. It contains the submissions that read as most AI-styled among those of the same assignment. In the
introductory course the code read as less AI-styled in general (a mean rating of 29.8, against 39.8 in the
operating systems course), so its most AI-styled quarter is less AI-styled than that of the operating systems course. To
compare the courses fairly, we also measured the rating on one scale for both, and asked how much the scores change when
the rating rises by the same amount, one standard deviation.

The submission score minus the oral score grew by 9.2 points in the introductory course and by 4.7 in the
operating systems course (difference 4.6 [$-0.1$, 9.3]). The oral score itself fell by 0.31 of a
standard deviation [0.01, 0.61] in the introductory course and by 0.13 [0.03, 0.23] in the
operating systems course. The gap between the two scores therefore grew with AI style at least as fast in the course that
forbade AI as in the course that permitted it. With the outside judges, the fall in the introductory course was smaller
(0.15 and 0.12), and the intervals include zero.

We also checked two results of Section~\ref{sec:results:policy}. The first is the relation with similarity to a
classmate's code in the introductory course. A submission that is similar to a classmate's is often similar to an AI
solution as well, so the relation could come from the similarity to AI. We therefore removed from both the similarity to a
classmate and the oral score the part that similarity to an AI solution predicts, and correlated what was left (a partial
correlation). The relation remained ($-0.19$ [$-0.35$, $-0.02$]). The second is the result for the
17 submissions at style level 2 or 3. It depends on where the line is drawn: when the 64 submissions at level
1 or above were compared with the rest, the difference in the oral score was 5.1 points.

\paragraph{The grading chain.} This part gives the details behind Section~\ref{sec:results:rescore}. The Examiner's marks
were lower for AI-styled code, and none of the checks changed this much. For each standard deviation of AI style, the
marks were lower by 0.10 of a standard deviation among answers to the same topic, by 0.09 after adjusting for
the length of the answer, and by 0.11 on the first question. The questions themselves do not explain this. Students
in the most AI-styled quarter did not receive harder questions. They received hard questions less often than students in
the least AI-styled quarter (32\% of their questions against 40\%), because the examination moves to an easier
question after a weak answer. The questions and the highlighted lines of code were about equally long in the two quarters.

The later steps added little. The Grader's revisions of the marks were almost unrelated to AI style ($+0.005$ points
[$-0.007$, $+0.016$] on the 1--5 scale for each standard deviation). The Grader then sets the oral score
within a range, which follows from the average mark and the highest difficulty reached (Section~\ref{sec:setting:system}).
AI-styled submissions were not placed clearly lower within this range ($-0.17$ points [$-0.57$,
$+0.23$]). Because the highest difficulty affects the oral score, we also checked whether the Examiner kept to the
rule that sets the difficulty of the next question. If it had withheld harder questions from students with AI-styled code,
their scores would be lower whatever they answered. This did not happen: the rule was broken in fewer than 2\% of
the steps in either direction, and no more often for AI-styled code.

The Examiner was also less sure that students with AI-styled code had written it. With each answer, it recorded how
confident it was that the student had written the code. This confidence was lower than ``high'' for 11\% of the
answers in the least AI-styled quarter and for 26\% in the most. Part of this followed from the lower marks, but
some of it remained when the marks were taken into account (2 percentage points [0.6, 3.8] for each
standard deviation). The Examiner may therefore have reacted to the style itself, which is one of the two reasons
considered in Section~\ref{sec:results:rescore}.

\paragraph{Kinds of question.} Every topic that the Examiner could ask about was tagged in advance with the kind of
understanding it tests (Section~\ref{sec:setting:system}). There were nine kinds: the flow of the code, edge cases, design
choices, interfaces, the connections between files, recursion, error handling, input and output, and what would happen if
the code were changed. The relation with AI style was strongest on questions about code flow (263 answers) and about
edge cases (223 answers). For each standard deviation of AI style, the Examiner's marks were lower by 0.22 of
a standard deviation on the first and by 0.15 on the second, and the outside judges gave nearly the same values.
Among the other common kinds, the relation was weakest on design choices (0.05, 383 answers). The Examiner and
the judges differed most clearly on questions about interfaces (327 answers), where the Examiner's marks were lower
by 0.10 and the judges' by 0.02. With the judges' scores, the relation differed significantly between the nine
kinds ($p = .02$ with the comment-stripped code and .01 with the question only). With the Examiner's marks it
did not ($p = .32$), so the comparison between kinds is only suggestive.

\paragraph{The re-scored answers.} The outside judges were stricter than the Examiner, and least so for the most AI-styled
code. On the 1--5 scale, the mean mark was 3.41 from the Examiner, 3.13 from the judges who saw the
comment-stripped code and 3.17 from those who saw only the question. With the comment-stripped code, the judges
marked 0.33 points lower than the Examiner in the least AI-styled quarter and 0.21 lower in the most. For a
whole examination, the two re-scores correlated .79 and .77 with the oral score.

The results were similar when we analyzed single answers (1,650) in place of whole examinations. For each standard
deviation of AI style, the marks were lower by 0.100 of a standard deviation [0.043, 0.152] with the
Examiner, by 0.062 [0.007, 0.113] with the comment-stripped code and by 0.052 [$-0.008$,
0.108] with the question only. The difference from the Examiner was 0.038 [0.008, 0.068] and
0.048 [0.017, 0.080]. For the two LLM similarity instruments, the Examiner and the judges who saw the
comment-stripped code were closer (0.128 and 0.100 for the nearest peer, 0.134 and 0.115 for the
nearest AI solution). These analyses leave out questions that the student had switched and answers after which the
Examiner turned to a flaw in the code. Including them, or every answer, changed none of the values for the AI-style rating
by more than 0.013.

The comments in the code could also explain the difference between the Examiner and the outside judges. During the
examination, students saw their code with its comments, and a student who does not understand the code can still answer
from what a comment says. The Examiner also saw the comments and could give such an answer a lower mark. The outside judges
did not see them, and could take the answer for the student's own explanation. We therefore looked for answers that use a
word that appears only in the comments of the file discussed. There was such a word in 39\% of the answers, slightly
more often for AI-styled code (4 percentage points for each standard deviation). Taking this into account did not
change the difference between the Examiner and the judges (0.039 with and without it), so we found no sign that the
comments explain it.

\paragraph{Agreement between the answers of one examination.} The marks of one student's three answers agreed only weakly.
Their intraclass correlation was .17 [.10, .25] after removing the effect of each question's difficulty
and position, and .13 without this step. Some of this is by design, since the three questions differ in focus and
difficulty. If they were all measures of the same ability, the mean of three answers would have a reliability of about
.37. To reach .70, which is commonly taken as the minimum for acceptable reliability, about 12 questions would
be needed (Spearman--Brown formula). The oral score is not this mean. The Grader judges the examination as a whole, and
Section~\ref{sec:setting:sample} describes the reliability of that score.

\clearpage

\end{document}